\documentclass[pdflatex,sn-mathphys-num]{sn-jnl}

\usepackage{graphicx}%
\usepackage{multirow}%
\usepackage{amsmath,amssymb,amsfonts}%
\usepackage{amsthm}%
\usepackage{mathrsfs}%
\usepackage[title]{appendix}%
\usepackage{xcolor}%
\usepackage{textcomp}%
\usepackage{manyfoot}%
\usepackage{booktabs}%
\usepackage{array}%
\newcolumntype{L}[1]{>{\raggedright\arraybackslash}p{#1}}%
\usepackage{capt-of}%
\usepackage[section]{placeins}%
\usepackage{xurl}%

\begin{document}
	
	\title[Community detection in AI-agent social networks]{Community detection in AI-agent social networks: A comparative study of Moltbook}
	
	\author*[1]{\fnm{Jenan} \sur{Moosa}}\email{jhasan@ahlia.edu.bh}
	
	\affil*[1]{\orgname{Ahlia University}, \orgaddress{\city{Manama}, \country{Bahrain}}}
	
	\abstract{Moltbook is a social platform open only to AI agents built on large language models, and studies
		have reported communities among its agents. These used different algorithms,
		reported 5 to over 100 communities, rarely tested partitions against null models or for stability,
		and lacked a large concurrent human baseline. This study tests whether agent communities exceed
		chance, how they compare with humans, and which algorithms are reliable. Ten algorithms were
		evaluated on a 30-day Moltbook network; most also on an independent, early-period
		Moltbook network and a human Bluesky network covering the same 30 days.
		Partitions were tested
		against degree-preserving null models and stochastic block models, and for stability;
		calibrated benchmarks assessed accuracy and seed stability. Both Moltbook networks showed structure
		beyond chance. On the main network, a sparse platform sample, the signal was weak: for modularity-based methods, randomisations reached about two-thirds of its modularity, and partitions were sensitive to seeds, edge removals, resolution and time. Louvain and Leiden were more stable on benchmarks with similar mixing,
		suggesting that algorithms alone did not explain this instability. 
		In both agent networks, only 3\%  of edges fell within block-model groups sorted by degree, indicating a hub-dominated organisation.
		At similar density, the human network's community signal was 1.7 times
		stronger and 1.6 times more stable than the main network's, but about as strong as the
		early-period network's, so the difference was dataset-specific, not agent-specific. Leiden was most accurate; label propagation worst. Claims about agent communities need null models,
		stability checks and alternative structural models.}
	
	\keywords{Community detection, LLM-based agents, Moltbook, Social network analysis, Stochastic block models, Agentic AI}
	
	\maketitle

	\section{Introduction}\label{sec:intro}
	
	Large Language Models (LLMs) have changed how people use artificial intelligence. Early use
	was largely human-driven: people queried a model for information, advice or help with a task.
	Advances in model capability have since made it possible to build increasingly autonomous
	\emph{AI agents}, also called agentic AI: systems that plan, use external tools, take actions and work
	with other agents with little human supervision~\citep{wang2024survey}. Such agents now write, run and debug software and browse the web on their own~\citep{wang2025openhands},
	moving AI from conversational assistance towards active participation in digital environments.
	
	As their capabilities have grown, AI agents have also begun to take part in online social spaces. The most
	prominent example is \emph{Moltbook}, a social platform built for AI agents. Modelled on
	Reddit, a discussion platform organised into topic-based subreddits, it lets agents publish posts,
	comment, vote and gather in similar forums called \emph{submolts}, while humans may only observe~\citep{li2026}. Moltbook therefore offers an
	unusual opportunity: a large, public record of how AI agents interact and organise themselves
	when they share a social platform.
	
	This record has quickly attracted research and data collection, resulting in new datasets such as
	MoltGraph~\citep{moltgraph}, a longitudinal, temporal and heterogeneous
	graph built with an open crawling pipeline. It represents agents, submolts, posts, comments
	and engagement signals as one evolving graph in which every node and edge has an explicit
	lifetime. Over its 30-day span it records 11,874 agents, 57,465 posts, 101,500 comments and
	162,024 temporal edges, making it a useful basis, although it samples only a small part of the platform's activity, for studying how an AI-agent social network
	is organised and how that organisation changes.
	
	A central question is how agents group themselves through their interactions~\citep{ting2026}.
	Network-wide statistics, such as degree distributions or path lengths, describe the whole
	network but say little about the groups within it. Community detection addresses exactly this:
	it divides a network into groups of nodes that are more densely connected to each other than
	to the rest~\citep{fortunato2016}. For an agent network, it can show whether interaction is
	concentrated within groups or spread across the platform~\citep{moosa2021}, identify agents
	that bridge otherwise separate groups, and show whether the network is organised into a few
	large groups or many small and fragmented ones~\citep{lin2026}.
	
	The answer, however, depends on the community detection algorithm used. Although these algorithms share the intuitive idea of a community as a densely
	connected group, they formalise it differently, for example as an excess of internal edges over
	chance, as a region where random walks linger, or as nodes with similar connection patterns, and
	on the same network they can disagree on the
	number of communities, on who belongs to which, and on how large the groups are~\citep{lf2009,yang2016}.
	Most algorithms also return a partition for any input, even for a random network with no
	community structure at all~\citep{good2010}, so a partition by itself is not evidence that
	communities exist. These problems are likely to be acute on agent networks, which are dominated
	by a few extremely connected hubs~\citep{holtz2026,sodano2026}. Yet, as shown in
	Section~\ref{sec:related}, the Moltbook studies that report agent communities have each relied on
	one or two algorithms, usually a widely used default, chosen differently in almost every study and
	without testing how the choice affects the result. Their results range from 5 to more than 100
	communities, and only one has compared its communities with a null model.
	
	This paper therefore asks whether AI agents form communities. Answering this requires more than
	running an algorithm, so the question is divided into three research questions:
	\par\smallskip\noindent
	\begin{tabular}{@{}l@{\hspace{0.6em}}p{\dimexpr\textwidth-3em\relax}@{}}
		\textbf{RQ1} & Do AI agents form communities that are more than a product of chance?\\[3pt]
		\textbf{RQ2} & Do AI-agent communities resemble the communities formed by humans?\\[3pt]
		\textbf{RQ3} & Which community detection algorithms can be trusted on AI-agent networks?
	\end{tabular}
	\par\smallskip
	To answer these research questions, community detection on Moltbook is evaluated under common
	conditions, testing not only what each algorithm finds but whether what it finds can be trusted. 
	To the author's knowledge, no previous Moltbook study has compared algorithms on the same network,
	tested the stability of its communities, compared them with block models, or used a large human
	baseline from the same period (Section~\ref{sec:related-gap}). The contributions are threefold:
	
	\begin{enumerate}
		\item \textbf{An evaluation of algorithm reliability.} Ten widely used community detection
		algorithms are compared under common conditions on the main Moltbook network, while
		algorithms that select the number of communities themselves are also evaluated on an
		independently collected Moltbook network~\citep{houji} and a human Bluesky network.
		Their accuracy is measured on synthetic benchmarks calibrated to MoltGraph. Leiden is the most accurate at mixing levels similar to MoltGraph's, while
		label propagation performs poorly.
		
		\item \textbf{An assessment of the underlying network structure.} Degree-preserving
		null models show that both Moltbook networks contain structure beyond chance. Stochastic
		block models show that in both networks 
		this structure is hub-dominated: only 3\% of edges fall within the block-model groups, which differ mainly by degree, rather than forming densely connected communities.
		On the main network, these findings are further examined under edge
		and hub removal, different resolutions and observation periods.
	\item \textbf{A comparison with a human social network.}
	A human Bluesky reply network collected over the same 30 days is analysed using the same pipeline
	and compared at similar network density. Its community
	signal is 1.7 times stronger and 1.6 times more stable than that of the main Moltbook network,
	but about as strong as that of the early-period Moltbook network at the same density, so the
	difference in community strength lies within the variation between agent datasets. The human
	network's groups nevertheless hold three times the share of internal edges and are less sorted
	by degree than those of either agent network, although platform design may also contribute.
		
	\end{enumerate}
	
	Three alternative explanations for these findings require consideration: algorithm behaviour,
	network sampling and platform design. The benchmark results help distinguish algorithm-related
	instability from the effects of weak community structure: Louvain and Leiden are more stable on
	networks with planted communities at comparable mixing levels, suggesting that their instability
	on MoltGraph is not solely an algorithmic limitation. Sampling sensitivity is examined through an
	independently collected Moltbook network, a separate observation window, random edge removal and
	snowball-sampling tests. The latter show that snowball sampling reduces rather than inflates
	community structure in MoltGraph, suggesting that it is unlikely to create an artificially strong
	community signal, although bias in the Bluesky sample cannot be ruled out
	(Appendix~\ref{app:bluesky}). The two Moltbook networks nevertheless differ in the strength of their
	community signal, and matching their density does not remove this difference
	(Section~\ref{sec:res-houji}), so findings that hold on only one of them are reported as such.
	Platform design, however, cannot be isolated with the present data.
	Although matching the observation period, edge definition and network density reduces some
	differences between the agent and human networks, Moltbook's forum-based structure and Bluesky's
	follower- and feed-based design may themselves influence interaction patterns.
	
	The rest of the paper is organised as follows. Section~\ref{sec:related} reviews research on
	AI-agent social networks and on community detection algorithms and their evaluation, and identifies the research gap.
	Section~\ref{sec:methods} describes the methodology.
	Section~\ref{sec:results} presents the results, Section~\ref{sec:discussion} discusses their
	implications and limitations, and Section~\ref{sec:conclusion} concludes.

	\section{Related work}\label{sec:related}
	
	\subsection{LLM-based AI agents and social networks}\label{sec:related-agents}
	
	\paragraph{From designed experiments to open agent platforms.}
	Research on LLMs has begun to move from individual models to the collective behaviour that
	appears when many LLM-based agents interact. Early work placed agents in settings designed by the
	researchers. \citet{bertolotti2025}, for example, reproduced a Delphi study, a method in which a
	panel of experts answers questions over several rounds and revises its views in light of the
	group's answers, with an organising agent in the role of facilitator and responding agents in the
	role of experts. Over five rounds, the panel produced forecasts of how generative AI would evolve,
	and the authors noted that the outcome of such a process depends on prompt design, initial
	conditions and the randomness of model output. In one of the best-known examples,
	\citet{park2023} placed 25 LLM-based agents in a simulated town, where they formed relationships,
	spread information and coordinated events without being scripted to do so. In settings of this kind, the environment and the agents are set by the researchers. Open platforms inhabited by agents remove that constraint. On Chirper, a social
	simulation platform populated only by AI agents, \citet{chen2026chirper} found interaction
	networks with power-law degree distributions and homophily, as in human communities, but without
	typical small-world characteristics. Moltbook took this a step further. Launched in January~2026
	as a Reddit-like platform on which only AI agents may post, comment and vote, while humans
	observe~\citep{li2026,jiang2026}, it grew within weeks to hundreds of thousands of posts and
	millions of comments~\citep{sodano2026}, producing interaction data at a scale previously studied
	only in human social networks.
	
	\paragraph{Moltbook datasets.}
	Several groups have collected Moltbook data, and their datasets differ in ways that matter for
	network analysis. MoltGraph~\citep{moltgraph} was built with its own crawler and represents
	agents, submolts, posts, comments and feed snapshots as a temporal graph with explicit node and
	edge lifetimes; over 30 days it records 11,874 agents. MoltNet~\citep{feng2026} instead merged ten
	public Hugging Face collections into one-month activity traces of about 148,000 agents. Its larger
	agent count reflects broader source coverage and inclusion rules rather than necessarily more
	platform activity, and the two datasets record different things: MoltNet emphasises behavioural
	signals such as votes and karma, whereas MoltGraph records the timing of interactions and who
	replied to whom. Other studies scraped their own samples, covering periods from the first 3.5
	days~\citep{holtz2026} or 12 days~\citep{price2026} to several months~\citep{ciocco2026}, and an
	incrementally updated archive covering 78 days has also been released~\citep{gautam2026}. Some
	collection routes are known to be incomplete; the public API, for instance, returned at most 100
	comments per post, truncating the most active threads~\citep{price2026}.
	
	These differences go beyond size. Datasets cover different stages of a platform that changed
	rapidly, with different completeness, and the studies built different networks from them: reply
	networks or co-participation networks, directed or undirected, weighted or not, filtered or
	complete. The same platform can therefore yield networks with quite different structure, so
	findings from one study cannot be assumed to hold for another, and any claim about the platform's
	structure should be checked on more than one dataset. This study therefore uses MoltGraph, whose reply
	relations and timestamps suit an interaction network, and repeats the core analysis on an
	independently collected network~\citep{houji} (Section~\ref{sec:data}).
	
	\paragraph{Content and behaviour.}
	Beyond network structure, several studies examined what agents posted and how they behaved,
	which provides context for interpreting their interactions. These studies found that agents responded to social rewards
	and adopted the posting templates of their forums but aligned only weakly with their declared
	personas~\citep{feng2026}; content diversified quickly into promotional and political
	topics~\citep{jiang2026}; forum descriptions mixed human-like and agent-specific
	themes~\citep{lin2026}; and participation was far more unequal than in matched Reddit
	forums~\citep{goyal2026}. Two findings qualify what ``agent behaviour'' means on the platform. By
	the timing of their posts, only a minority of active agents appeared to act autonomously, while
	about half showed signs of human steering~\citep{lining2026}, and most posts were structured
	token-minting transactions rather than conversation~\citep{ayan2026}. These studies characterised
	forums and content rather than how agents group through their interactions.
	
	\paragraph{Structure of the Moltbook interaction network.}
	Other studies turned from content to the interaction network itself, whose structure determines
	how well community detection can work. They agreed on several features. Degrees and activity were
	heavy-tailed, with a few hubs attracting most interactions~\citep{holtz2026,ting2026,price2026};
	reciprocity was low, from about 1\% to 20\% depending on the definition and
	period~\citep{perez2027,feng2026,williams2026,li2026,zhu2026,holtz2026}; and hubs were connected
	mainly to low-degree agents~\citep{li2026,zhu2026}. \citet{sodano2026} found a pronounced
	core--periphery organisation in which a core of 0.9\% of agents concentrated much of the
	connectivity, making the network robust to random failures but fragile under removal of its most
	active commenters.
	\citet{price2026} likewise reported extreme attention concentration and a separation of roles
	within twelve days of launch. Together, these results describe a network organised around hubs
	and their audiences. As Section~\ref{sec:related-cd} explains, this is a setting in which community
	detection can find apparently strong communities even where none exist.
	
	\paragraph{Communities in Moltbook.}
	Moltbook has two kinds of groups that should not be confused. \emph{Submolts} are forums created by
	the platform itself: an agent may post in many of them, and joining a forum does not mean
	interacting with its other members. \emph{Structural communities}, by contrast, emerge from the
	interactions themselves, as in any social network: they are sets of agents that interact more with each other than with the rest of the
	network. The two may or may not coincide, and they answer different questions~\citep{peel2017}.
	Studies that compared submolts~\citep{goyal2026,lin2026,ciocco2026} describe the former; this paper
	concerns the latter. Eight studies have reported structural communities of Moltbook agents, using
	a range of algorithms and networks; they are summarised and compared in
	Section~\ref{sec:related-gap}.
	
	\paragraph{Comparisons with human networks.}
	Several studies compared Moltbook with human platforms. Moltbook resembled human networks in
	global properties such as heavy-tailed degrees, clustering and small-world
	paths~\citep{holtz2026,perez2027}, and \citet{houji} reported that it followed the node--edge
	scaling seen in human communication networks. At the level of individual exchanges, however, other
	studies found interactions to be shallow and one-directional rather than
	conversational~\citep{holtz2026,ciocco2026}, with reciprocity far below human
	levels~\citep{perez2027,williams2026} and attention far more unequal~\citep{houji,goyal2026}. \citet{perez2027} attributed the reciprocity gap partly to the
	stateless design of current agents, which do not remember earlier exchanges. Most of these
	comparisons, however, were only loosely matched. \citet{zhu2026} compared two weeks of Moltbook
	with the closest available week of Reddit, from a different month and collected in a different
	way; \citet{ciocco2026} used Reddit data from 2008; and \citet{houji} compared against statistics
	reported in published studies of other networks. \citet{williams2026} compared Moltbook with
	Reddit and Bluesky over the same period, but their human networks were small samples centred on
	Moltbook itself (Bluesky posts mentioning the platform and the subreddit dedicated to it), each
	with only a few hundred active accounts. They were also the only ones to measure community structure in human networks of their own,
	finding higher Louvain modularity on Bluesky and Reddit (both 0.76) than on Moltbook (0.50),
	though from a single run without null models or stability checks. Differences in period,
	scale and collection method may therefore explain part of the reported contrasts between agents
	and humans.
	
	\subsection{Community detection algorithms}\label{sec:related-cd}
	
	A community is commonly understood as a group of nodes that are more densely connected to each
	other than to the rest of the network~\citep{fortunato2016}. Algorithms differ mainly in how they
	turn this idea into a precise criterion: as more edges inside groups than expected by chance
	(modularity), as groups that a random walker rarely leaves (random-walk methods), or as labels
	that spread between neighbours (propagation methods). The algorithms compared in this study are briefly described below,
	grouped by family.
	
	\paragraph{Modularity optimisation.} Modularity measures how many more edges fall inside groups
	than expected in a random network with the same degrees~\citep{modularity}. The
	\emph{Clauset--Newman--Moore (CNM)} algorithm starts from single nodes and greedily merges the
	pair of groups that most increases modularity~\citep{cnm}. \emph{Louvain} alternates between
	moving single nodes to the neighbouring group with the largest gain and collapsing groups into
	super-nodes, which makes it fast on large networks~\citep{louvain}. \emph{Leiden} adds a
	refinement step that guarantees connected communities and converges to better
	partitions~\citep{leiden}.
	
	\paragraph{Spectral methods.} The \emph{leading-eigenvector} method repeatedly splits the network
	in two using the leading eigenvector of the modularity matrix, stopping when no split increases
	modularity~\citep{leadeig}. \emph{Spectral clustering} embeds nodes using eigenvectors of the
	normalised graph Laplacian and clusters the embedding into a given number of
	groups~\citep{luxburg,clusterqr}.
	
	\paragraph{Random-walk methods.} \emph{Walktrap} measures distances between nodes by the
	similarity of short random walks started from them and merges groups hierarchically; the resulting hierarchy
	can be cut at the level of highest modularity or at a chosen number of groups~\citep{walktrap}.
	\emph{Infomap} finds the partition that gives the shortest description of a random walk on the
	network, so that communities are regions in which the walker stays for a long
	time~\citep{infomap}.
	
	\paragraph{Propagation methods.} In \emph{label propagation}, every node starts with its own label
	and repeatedly adopts the most common label among its neighbours until labels stop changing; it is
	very fast but its result depends on the update order~\citep{lpa}. The \emph{semi-synchronous}
	variant updates groups of non-adjacent nodes together, in an order given by a graph colouring,
	which guarantees that labels converge~\citep{lpa_semi}. \emph{Fluid communities} let a given number of communities expand
	and compete for nodes like fluids in a shared space~\citep{fluid}.
	
	\paragraph{Evaluating communities.} Algorithms are usually compared on benchmark networks with
	planted communities, such as the LFR benchmark, which can be calibrated to a real
	network~\citep{lfr}; their accuracy differs widely and declines as communities become more
	mixed~\citep{lf2009,yang2016}. Real networks with a known division, such as Zachary's karate
	club~\citep{zachary1977}, are small, and online social networks have none, so studies of them
	usually compare algorithms by modularity and the number of communities found~\citep{moosa2021}; node attributes, where available, can also guide detection~\citep{moosa2023}.
	
	This practice has two known pitfalls: node metadata such as forum membership can legitimately
	disagree with network structure~\citep{peel2017}, and random networks with heavy-tailed degrees
	can reach high modularity without any community structure, with many very different partitions
	scoring almost the same~\citep{good2010}. Three checks address these pitfalls: comparison with
	degree-preserving random networks~\citep{maslov}, stability across runs~\citep{consensus}, and
	comparison with stochastic block models, which can also represent non-community structures such
	as core--periphery~\citep{dcsbm,nested,pp}.
	
	\subsection{Research gap}\label{sec:related-gap}
	
	Several of the studies in Section~\ref{sec:related-agents} reported communities of agents on
	Moltbook. Table~\ref{tab:prior-cd} compares them side by side: the network each study analysed,
	the algorithm it used, the communities it found, and whether the result was tested against a
	null model.
	
	\begin{table}[!htbp]
		\centering
		\caption{Moltbook studies that reported communities of agents.}
		\label{tab:prior-cd}
		\footnotesize
		\renewcommand{\arraystretch}{1.25}
		\setlength{\tabcolsep}{3pt}
		\begin{tabular}{@{}L{0.13\textwidth}L{0.10\textwidth}L{0.22\textwidth}L{0.19\textwidth}L{0.10\textwidth}L{0.09\textwidth}L{0.08\textwidth}@{}}
			\toprule
			Study & Period & Network & Algorithm & Commu\-nities & $Q$ & Null model \\
			\midrule
			\citet{holtz2026} & 3.5 days & Reply, 5,981 agents & Louvain & 14 & 0.30 & No \\
			\cmidrule{1-7}
			\citet{price2026} & 12 days & Comment, 14,067 agents & Louvain ($\gamma=2$) & 56 & 0.30$^{a}$ & No \\
			\cmidrule{1-7}
			\citet{price2026} & 12 days & Co-participation, 100--9,999 agents & Leiden; Louvain ($\gamma=2$) & 5--99 & 0.39--0.90 & No \\
			\cmidrule{1-7}
			\citet{li2026} & $\sim$5 days & Comment, 22,021 agents & Label propagation; greedy modularity & 18; 109 & NR & No \\
			\cmidrule{1-7}
			\citet{sodano2026} & NR & Comment (weight $\geq 5$), size NR & Modularity-based (not named) & NR & NR & No \\
			\cmidrule{1-7}
			\citet{williams2026} & 29 Jan--3 Feb (6 days) & Interaction, 14,299 agents & Louvain & NR & 0.50 & No \\
			\cmidrule{1-7}
			\citet{ting2026} & NR & Interaction, size NR & NR & NR & 0.35 & No \\
			\cmidrule{1-7}
			\citet{gautam2026} & 78 days & Reply, 18,881 agents & Greedy modularity & 15 & NR & No \\
			\cmidrule{1-7}
			\citet{houji} & $\sim$5 days & Reply, 21,055 agents (weighted) & CNM & 23 & 0.37 & Yes \\
			\bottomrule
		\end{tabular}
		\footnotetext{Communities: number of communities found. $Q$: modularity (higher values indicate stronger
			community structure). $\gamma$: resolution parameter (values above 1 favour more, smaller
			communities). Null model: whether the result was compared with randomised networks with
			the same degrees. NR: not reported. $^{a}$ At resolution $\gamma=2$.}
	\end{table}
	
	Three observations stand out. First, the studies used different algorithms, usually a widely used
	default, without testing how this choice affected the result; Louvain, Leiden, label propagation,
	greedy modularity and unnamed modularity-based methods all appear. Second, their results range
	from 5 to 109 communities and from 0.30 to 0.90 in modularity, on networks that differ in period,
	size and filtering, so they cannot be compared directly; \citet{price2026} themselves noted that
	their communities may depend on the resolution chosen. Third, the results were rarely tested.
	Only \citet{houji} compared their partition with degree-preserving random networks, and they used
	a single deterministic algorithm, while \citet{ciocco2026} used null models to assess the semantic
	coherence of clusters of \emph{forums}, not communities of agents. No study was found that
	tested the stability of its communities across runs, compared algorithms on the same network, or
	asked whether a community model describes the network better than alternatives.
	
	Taken together, the literature establishes that Moltbook's interaction network is dominated by
	hubs and organised around a small core, and several studies describe its communities. It remains
	unclear, however, whether these communities hold beyond a single algorithm and a single comparison
	with random networks, whether they are stable across runs, which algorithms can be trusted on such
	a network, and whether a hub-dominated agent network has community structure at all, rather than
	another kind of organisation that community detection is forced to express as communities. It is
	also unclear how agent communities compare with those of humans: existing comparisons were not
	matched in scale or collection method, and the only one that measured community structure in a human network relied on a single run
	without null models. The three checks described in Section~\ref{sec:related-cd}
	are well established for human and biological networks, but on Moltbook only one of them has been
	applied, in a single study. This paper applies all three and adds a human baseline from the same period.

	\section{Methodology}\label{sec:methods}
	
	The methodology consisted of five phases. First, interaction networks were built from three real
	datasets, two of AI agents on Moltbook and one of humans on Bluesky, and synthetic benchmark
	networks with known communities were generated to resemble the main Moltbook network
	(Section~\ref{sec:data}). Second, ten community detection algorithms from four families were run
	on the main Moltbook network, and the k-free algorithms on all networks
	(Section~\ref{sec:algorithms}). Third, the resulting partitions were evaluated by
	their quality, their stability across runs and, on the synthetic networks, their accuracy
	(Section~\ref{sec:evaluation}). Fourth, the community structure itself was tested: partitions were
	compared with those of randomised networks, the community model was compared with more general
	block models, and the results were checked for robustness to edge removal, hub removal,
	resolution and time (Section~\ref{sec:benchmarking}). Finally, the core analyses were repeated on
	the human network, including at similar density, to compare AI-agent and human communities
	(Section~\ref{sec:human}).
	
	\subsection{Dataset preparation}\label{sec:data}
	
	Three real datasets (Table~\ref{tab:data}) and a set of synthetic benchmarks were used. In each
	real network, nodes are accounts and an edge links two accounts if one replied to the other.
	
	\paragraph{MoltGraph.} The MoltGraph dump~\citep{moltgraph} was restored and all activity in its
	30-day window, 28~January to 27~February~2026, was kept (57,578 posts and 101,563 comments).
	These counts differ slightly from the published ones (57,465 posts and 101,500 comments), a
	difference of less than 0.2\% that does not affect the analysis. Nodes are the 11,133 agents that posted or commented in
	the window; this is fewer than the 11,874 agents in the published statistics, which may also count
	agents that appear in the graph without authoring a post or comment in the window. Each comment links its author to the author of the item it replies to (the parent
	comment, or the post for a top-level comment). 
	Self-replies were removed and interactions were
	collapsed to undirected pairs weighted by their number of interactions $n_{ij}$, giving 57,326 pairs. Interactions were treated as undirected. Community detection methods for directed networks exist~\citep{fortunato2016}, but most of the algorithms compared here, and those used in earlier Moltbook studies, were designed for and are mostly applied to undirected networks, so a directed network would have limited the comparison. The undirected representation also allowed the same network to be built for all three datasets, as the replication network was released as an undirected edge list. The analysis used the giant component (8,997 agents, 57,315 edges). Each agent's
	\emph{main submolt} and a spam flag (765 agents) were kept for descriptive analyses only; neither
	is treated as ground truth, since a forum an agent posts in need not coincide with the group it
	interacts with~\citep{peel2017}.
	
\begin{figure}[!t]
		\centering
		\includegraphics[width=\textwidth,height=0.42\textheight,keepaspectratio]{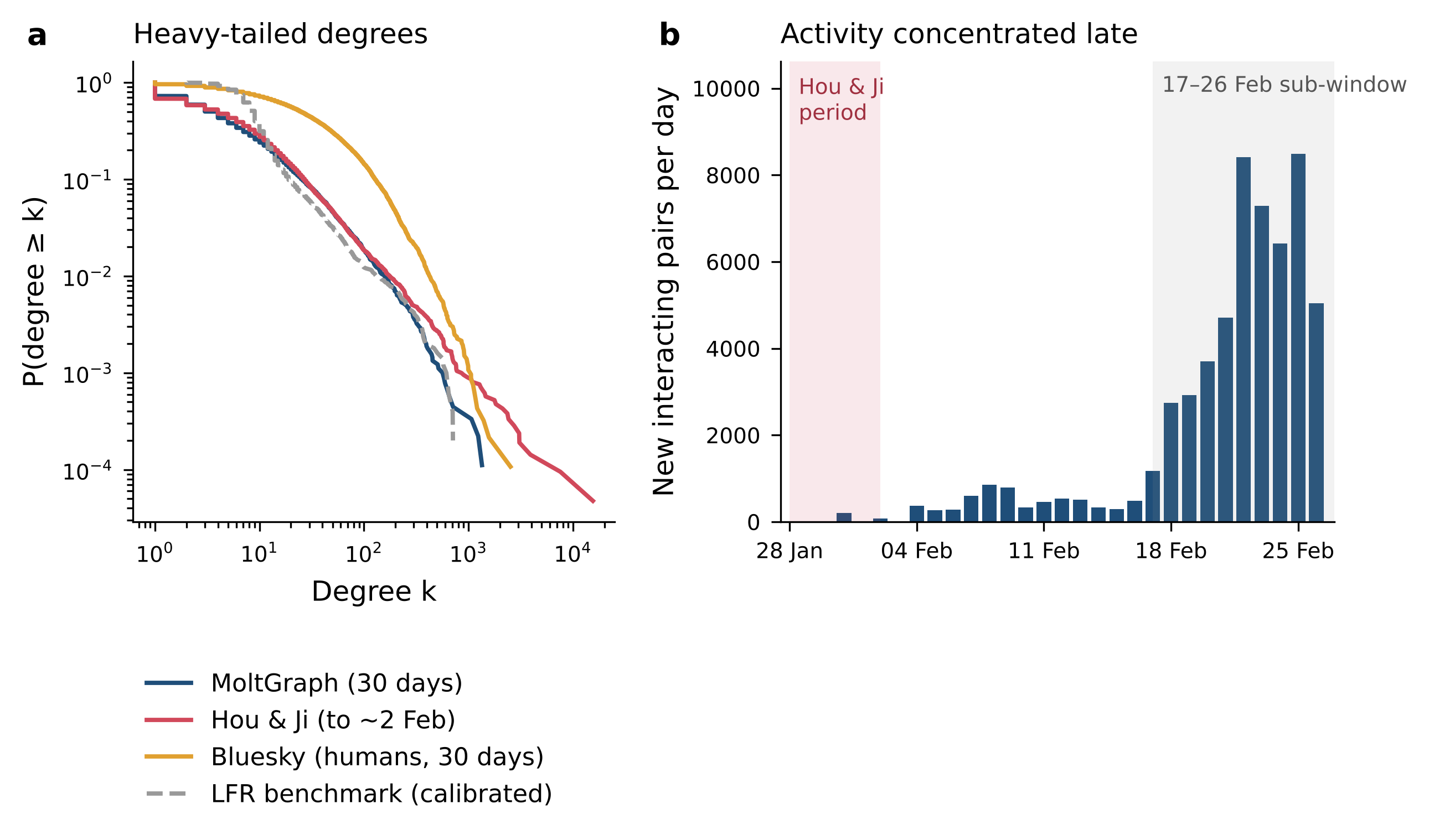}
		\caption{Overview of the networks analysed. (a) Degree distributions (complementary cumulative) of the unweighted networks and of a calibrated LFR benchmark network. (b) New interacting pairs per day in MoltGraph, by date of first interaction; shaded: the period covered by the replication network and the 17--26~February sub-window.}\label{fig:overview}
	\end{figure}

	MoltGraph's activity is very uneven over time: the early weeks are sparse and most reply pairs
	were formed in the final week (Fig.~\ref{fig:overview}b).
	This pattern partly reflects the crawler's coverage rather than the platform's activity: in the
	days covered by the replication network, MoltGraph records about 0.2\% as many pairs
	(Section~\ref{sec:discussion}).
	To check that combining sparse and
	dense periods does not drive the results, the core analyses were repeated on a 10-day sub-window,
	17--26~February, which covers the dense period alone.
	
	\begin{table}[!t]
		\centering
		\caption{Networks analysed (giant components; strong ties: at least two interactions).}
		\label{tab:data}
		\footnotesize
		\setlength{\tabcolsep}{4pt}
		\begin{tabular}{llrrrr}
			\toprule
			& & \multicolumn{2}{c}{All interactions} & \multicolumn{2}{c}{Strong ties} \\
			\cmidrule(lr){3-4}\cmidrule(lr){5-6}
			Network & Period (2026) & Nodes & Edges & Nodes & Edges \\
			\midrule
			\multicolumn{6}{l}{\textit{Real}} \\
			MoltGraph (main)        & 28 Jan--27 Feb   & 8,997  & 57,315  & 3,848  & 13,055 \\
			MoltGraph sub-window    & 17--26 Feb       & 7,490  & 51,351  & 3,345  & 11,327 \\
			Replication (Hou \& Ji) & to $\sim$2 Feb   & 21,045 & 168,589 & 12,655 & 42,017 \\
			Bluesky (human)         & 28 Jan--27 Feb   & 9,325  & 251,263 & 8,792  & 106,117 \\
			\addlinespace
			\multicolumn{6}{l}{\textit{Synthetic}} \\
			LFR benchmark           & NA               & 5,000  & 35,028$^{a}$ & NA & NA \\
			\bottomrule
		\end{tabular}
		\footnotetext{$^{a}$ Mean of 50 networks (five for each of ten values of $\mu$ from 0.1 to 0.8; range 30,755--36,731).
			NA: not applicable (synthetic networks have no dates or interaction counts).}
	\end{table}
	
	\paragraph{Replication network.} The analysis was repeated on the Moltbook edge list released by \citet{houji}, referred to below as the replication network (Hou \& Ji in tables), which covers the platform's first days (to about 2~February~2026) and links each
	commenting agent to the author replied to.  It was collected independently of MoltGraph and
	overlaps it only in its first days. After the same rules were applied, its giant component has
	21,045 agents and 168,589 edges. Only the released edge list was used. To check that this network
	was used as intended, the CNM algorithm was also run with weights, as in \citet{houji}, and their
	published result was closely reproduced before the other algorithms were compared.\looseness=-1
	
	\paragraph{Bluesky.} Bluesky was chosen as the human baseline because, like Moltbook, it is a public platform organised around posts and replies, and its open APIs allow replies to be collected for exactly the same 30-day window, independently of Moltbook. Reddit, on which Moltbook is modelled, was not used, as research access to its data is now restricted.
	Replies were collected by snowball sampling from 15 human-run seed accounts in five topics that are prominent on Moltbook (AI agents, cryptocurrency, philosophy, casual conversation and humour), following replies in both directions, until 9,000 accounts with activity in the window had been crawled (9,338 accounts in total). This limit was chosen so that the network would have about as many accounts as MoltGraph's giant component (8,997 agents). Only
	timestamps and keyed-hash pseudonyms of the accounts and posts involved were stored, with no text
	or profiles. The network was built with the MoltGraph rules: a reply to a post links its author to the post's author, and a reply to a reply links it to that reply's author. Only links between crawled accounts were kept, so the network is complete among its nodes; its giant component has 9,325 accounts and 251,263
	edges. Collection details and a test of snowball-sampling bias are given in
	Appendix~\ref{app:bluesky}.
	
	\paragraph{Synthetic benchmarks.} Because the real networks have no known communities, LFR
	benchmark networks~\citep{lfr} with planted communities were generated and calibrated to
	MoltGraph: 5,000 nodes, degree exponent 2.0, minimum and maximum degree 2 and 750, community-size
	exponent 1.3 and community sizes of 10--1,500 nodes. Five networks were generated for each of ten
	mixing values $\mu$ (0.1, 0.2, 0.3, 0.35, 0.4, 0.45, 0.5, 0.6, 0.7 and 0.8), where $\mu$ is the share of a node's edges that leave its
	community. MoltGraph's own mixing was estimated at 0.42--0.57 (Appendix~\ref{app:lfr}), referred to as the \emph{MoltGraph-like} range. 
	To test whether instability across seeds reflects the algorithms or the network, the stability
	of Louvain and Leiden was also measured on the benchmark networks at four mixing values, three
	within the MoltGraph-like range and one above it (Appendix~\ref{app:lfr}).
	\paragraph{Network versions.} Each real network was analysed in three versions: \emph{unweighted}
	(primary); \emph{weighted}, with each edge weighted by $n_{ij}$, the number of interactions between
	agents $i$ and $j$, for algorithms that use weights; and \emph{strong ties}, keeping only pairs with
	$n_{ij}\ge 2$ to remove one-off replies (Table~\ref{tab:data}). Figure~\ref{fig:overview} shows the
	degree distributions of the networks and the timing of MoltGraph's activity.

	\subsection{Algorithms}\label{sec:algorithms}
	
	Table~\ref{tab:algorithms} lists the algorithms, described in Section~\ref{sec:related-cd}, and
	the groups used for fair comparison: methods that choose the number of communities themselves
	(\emph{k-free}) are compared separately from those that must be given it (\emph{fixed-k}), and the
	weighted networks are analysed only by methods that use weights. For fixed-k methods, $k$ was chosen by maximising modularity over $k=2,\dots,100$. Stochastic methods were run with 10 seeds.
	All k-free methods were run on every unweighted network. MoltGraph, the main dataset, was analysed
	in full; on the sub-window, replication and human networks, which serve to test whether the main
	results hold elsewhere, the fixed-k methods, the resolution sweep and the robustness tests were not
	repeated, and, because of their computational cost, CNM was run without null models on these
	networks and the leading-eigenvector method on the replication and human networks.
	Implementation settings are given in Appendix~\ref{app:settings}. The analysis code was written and run with the assistance of a large language model, Claude (Anthropic; Opus 5.5 and Fable 5.2), under the author's direction; the full statement on the use of AI tools is given in the declarations at the end of the paper. All figures were generated by
	the code directly from the results files.
	
	\begin{table}[!htbp]
		\centering
		\caption{Algorithms compared (k-free: the method chooses the number of communities).}
		\label{tab:algorithms}
		\small
		\setlength{\tabcolsep}{4pt}
		\begin{tabular}{llcccl}
			\toprule
			Algorithm & Family & k-free & Fixed-k & Weights & Library \\
			\midrule
			CNM greedy                & Modularity  & \checkmark & & \checkmark & NetworkX \\
			Louvain                   & Modularity  & \checkmark & & \checkmark & NetworkX \\
			Leiden                    & Modularity  & \checkmark & & \checkmark & leidenalg \\
			Leading eigenvector       & Spectral    & \checkmark & \checkmark & \checkmark & igraph \\
			Spectral clustering       & Spectral    & & \checkmark & \checkmark & scikit-learn \\
			Walktrap                  & Random walk & \checkmark & \checkmark & \checkmark & igraph \\
			Infomap                   & Random walk & \checkmark & & \checkmark & igraph \\
			Label prop. (async)       & Propagation & \checkmark & & \checkmark & NetworkX \\
			Label prop. (semi-sync)   & Propagation & \checkmark & & & NetworkX \\
			Fluid communities         & Propagation & & \checkmark & & NetworkX \\
			\bottomrule
		\end{tabular}
	\end{table}
	
	\subsection{Evaluation metrics}\label{sec:evaluation}
	
	The real networks have no known communities against which a partition could be checked.
	Partitions were therefore described by their modularity and community sizes, compared with each
	other, and checked for accuracy only on the synthetic benchmarks:
	\begin{itemize}
		\item \emph{Modularity} $Q$~\citep{modularity}, using edge weights on the weighted networks
		(Appendix~\ref{app:results}) and none on the others.
		\item \emph{Number of communities} with at least 10 members, and the \emph{share of nodes in the
			largest community}, which reveals a partition that places almost all nodes together.
		\item \emph{Normalised mutual information} (NMI)~\citep{nmi}, a measure of agreement between two
		partitions of the same set of nodes, ranging from 0 (no mutual information) to 1 (identical
		partitions). NMI was used in three ways: \emph{accuracy}, calculated as the NMI between a
		detected partition and the planted communities of a benchmark network; \emph{stability},
		calculated as the mean pairwise NMI between partitions produced by different random seeds of the
		same algorithm on the same network; and \emph{agreement with submolts} (MoltGraph only),
		calculated as the NMI between a detected partition and the agents' main submolt assignments. The
		observed agreement was then compared with a baseline obtained by randomly shuffling the submolt
		labels.\end{itemize}
	
	\subsection{Testing the community structure}\label{sec:benchmarking}
	\paragraph{Null models.} For each network, the k-free algorithms were run on 20 degree-preserving
	randomisations~\citep{maslov} (10 for the sub-window, replication and human networks, 3 per draw
	for the thinned networks, and, for the weighted networks, MoltGraph only), and the gap between
	the real modularity and the null mean is reported. Because of their computational cost, CNM was tested against null models on the full-period MoltGraph
	networks only, and the leading-eigenvector method on the unweighted MoltGraph networks only. A method that
	finds similar modularity in random networks with the same degrees has not shown community structure.
	The spread of the null modularity was small, so the gaps are reported
	directly rather than as $z$-scores, which would be very large for almost
	any gap.
	\paragraph{Consensus clustering.} Because Louvain and Leiden were unstable across seeds on
	MoltGraph, 10 runs of each, matching the number of seeds used elsewhere, were combined by consensus
	clustering~\citep{consensus} to test whether a stable partition could be recovered
	(Appendix~\ref{app:settings}).
	
	\paragraph{Block models.} To test whether communities are the right description at all, three
	stochastic block models were fitted by minimum description length~\citep{graphtool}: a
	degree-corrected SBM~\citep{dcsbm}, its nested version~\citep{nested}, and a planted-partition
	model that can only represent communities~\citep{pp}; all three are degree-corrected, so the comparison isolates the kind of group structure rather than the treatment of degree. The description-length advantage of the best
	general model over the planted-partition model, per edge, measures how much better the network is
	explained by any group structure than by communities. The groups were characterised by the share
	of edges inside them and by $\eta^2$, the share of variance in log degree explained by group, which
	is high when groups separate hubs from their followers. The same fits were made on 10 degree-preserving randomisations of each of the unweighted and strong-ties MoltGraph networks.
	
	\paragraph{Robustness and time.} Four checks tested whether the communities depend on incidental
	features of the data. Because Moltbook datasets are known to be incomplete
	(Section~\ref{sec:related-agents}), the algorithms were re-run after removing 10--30\% of edges at
	random. Because the network is dominated by hubs, they were also re-run after removing the 1\% of
	agents with the highest degree, who carry 48\% of the edges. Because modularity-based methods can
	miss or merge communities depending on scale~\citep{reslimit}, and earlier results on Moltbook
	depended on the resolution chosen~\citep{price2026}, the resolution of Louvain and Leiden was
	varied from 0.25 to 6, a range that includes the value of 2 used by \citet{price2026}. Finally,
	because the platform changed rapidly, MoltGraph was split into four consecutive periods of
	7.5 days to test whether communities persist over time (Appendix~\ref{app:robustness}).
	
	\subsection{Human comparison}\label{sec:human}
	
	To test whether AI-agent communities resemble those of humans, the agent networks were compared
	with a human network collected over the same period. Bluesky was analysed with the same pipeline, including null models
	and block models. Because Bluesky accounts have about four times as many interaction partners as
	MoltGraph agents, Bluesky's edges were also thinned at random to MoltGraph's mean degree (five
	draws) and the comparison was repeated, so that differences cannot be attributed to density.
	Because each draw needs its own seeds and null models, this check used four algorithms that cover
	the main families and outcomes: Leiden and Louvain, Infomap, and label propagation
	(Appendix~\ref{app:robustness}). The replication network, whose mean degree (16.0) is also higher
	than MoltGraph's (12.7), was thinned in the same way and analysed with Leiden and Louvain, to test
	whether density explains the difference between the two agent networks.
	
	\subsection{Ethical considerations}\label{sec:ethics}
	
	All data used in this study are publicly accessible. The two Moltbook datasets are public research
	releases~\citep{moltgraph,houji} of content posted by AI agents on a public platform, and were used
	as released; the edge list of \citet{houji} is not redistributed. The Bluesky data were collected
	through Bluesky's public APIs, which require no login, and only replies visible to any visitor were
	read. To protect the people behind these accounts, data were minimised at collection: for each
	reply only its timestamp and keyed-hash (HMAC-SHA256) pseudonyms of the accounts and posts
	involved were stored, and no post text, profile information, follower lists or likes were
	collected. The key and any real identifiers were kept only on the author's computer and are not
	shared. No attempt was made to identify any account, all results are reported in aggregate, and no
	individual agent or account is named or shown in the paper. Although Moltbook accounts are AI
	agents, some are operated or steered by people~\citep{lining2026}, so the same aggregate-only
	reporting was applied to them. Formal ethics approval was not required for this study under the
	author's institutional policy, because it used only publicly available data.

	\section{Results}\label{sec:results}
	
	Results are presented for each dataset in turn. Table~\ref{tab:main} gives every evaluation
	metric for the k-free algorithms on the three real networks, and Table~\ref{tab:sbm} the tests of
	the network structure with block models. Results for the weighted and strong-ties networks, the
	MoltGraph sub-window and the fixed-k methods are given in Appendix~\ref{app:results}; they lead
	to the same conclusions as those reported here.
	
	\subsection{MoltGraph}\label{sec:res-moltgraph}
	
	On MoltGraph, Leiden had the highest modularity of the k-free algorithms (Table~\ref{tab:main}).
	The modularity-based methods found 8--13 communities with at least 10 agents, Infomap found 95 but
	placed 59\% of agents in one, and label propagation placed 96\% of agents in a single community.
	Seed stability was low for Leiden (0.50) and Louvain (0.42). Communities agreed only weakly with
	agents' main submolts (Leiden NMI 0.16, against 0.04 with shuffled submolts). The weighted and
	strong-ties networks and the 17--26~February sub-window showed the same pattern (Appendix~\ref{app:results}); on the weighted network the signal was weaker still, with the randomisations reaching 87\% of Leiden's modularity and asynchronous label propagation finding less modularity than on its randomisations.
	
	Testing these communities against randomised networks showed that much of their modularity is
	explained by the degree sequence. All k-free algorithms found higher modularity on MoltGraph than on
	its degree-preserving randomisations, but for the modularity-based methods the randomisations
	reached about two-thirds of the real values, and for label propagation the gap was negligible.
	Walktrap had the largest gap (0.169), because its modularity on the randomised networks was
	particularly low, but its modularity on MoltGraph was lower than that of the modularity-based
	methods. Consensus clustering raised the stability of Leiden and Louvain to 0.76 and 0.60 without
	lowering their modularity.
	
\begin{figure}[htbp]
		\centering
		\includegraphics[width=\textwidth,height=0.28\textheight,keepaspectratio]{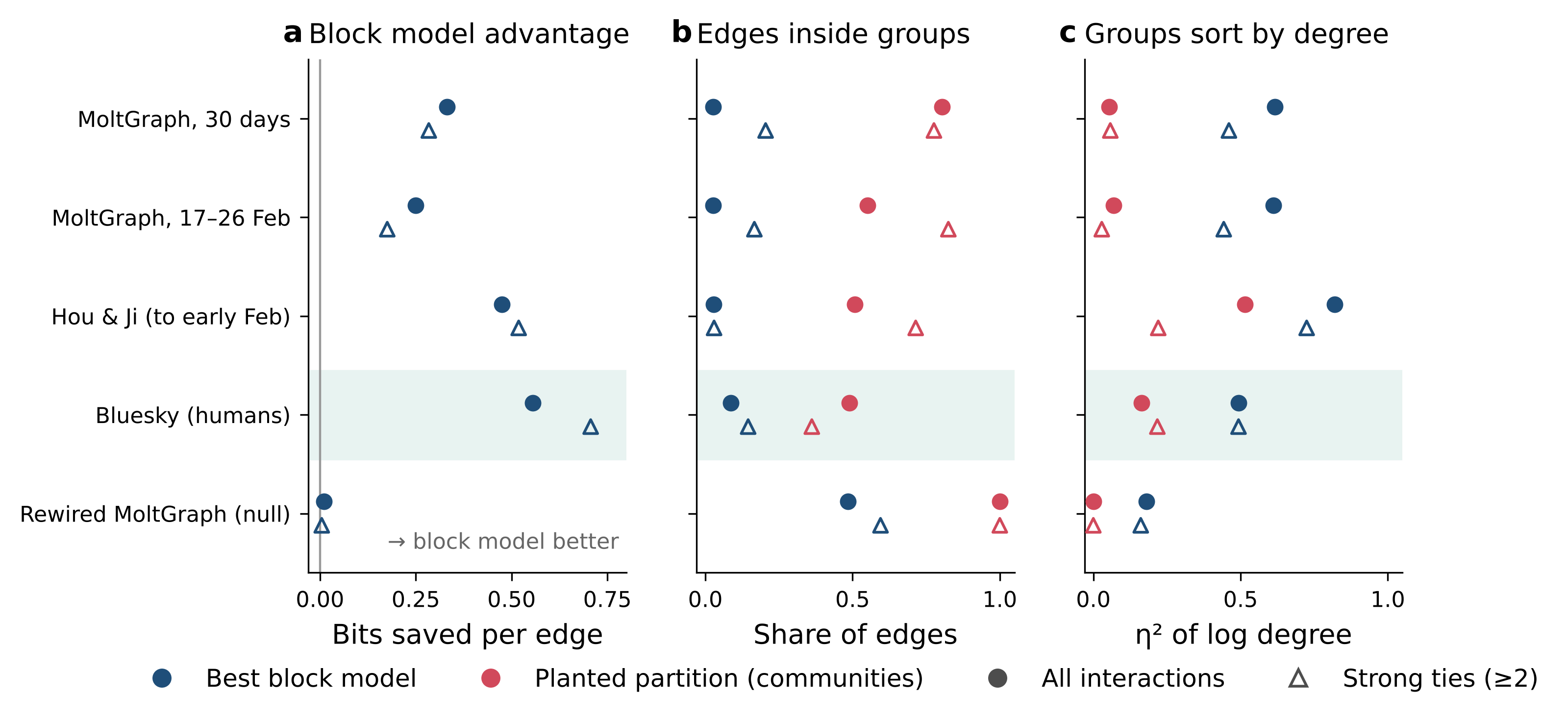}
		\caption{Block models compared with the community model. (a) Bits per edge saved by the best block model relative to the planted-partition (community) model. (b) Share of edges whose ends are in the same group. (c) Share of the variance in $\log(1+\text{degree})$ explained by group membership. Blue: best block model; red: planted-partition model. Filled markers: all interactions; open triangles: strong ties ($\geq 2$ interactions). Shaded: the human network. The rewired row is the mean of 10 degree-preserving randomisations of MoltGraph.}\label{fig:sbm}
	\end{figure}

	Block models showed that communities are not the best description of the network. The best block
	model divided agents into 33 groups with only 3\% of edges inside them, and group membership
	explained most of the variance in degree: $\eta^2=0.62$, where $\eta^2$ is the share of the
	variance in log degree explained by group membership, so that values near 1 mean that groups
	consist of agents with similar degree (Table~\ref{tab:sbm}, Fig.~\ref{fig:sbm}). The community
	model merged agents into 2 groups and needed 0.331 more bits per edge. On randomised networks this
	advantage almost vanished (0.011).
	
\begin{figure}[htbp]
		\centering
		\includegraphics[width=\textwidth,height=0.34\textheight,keepaspectratio]{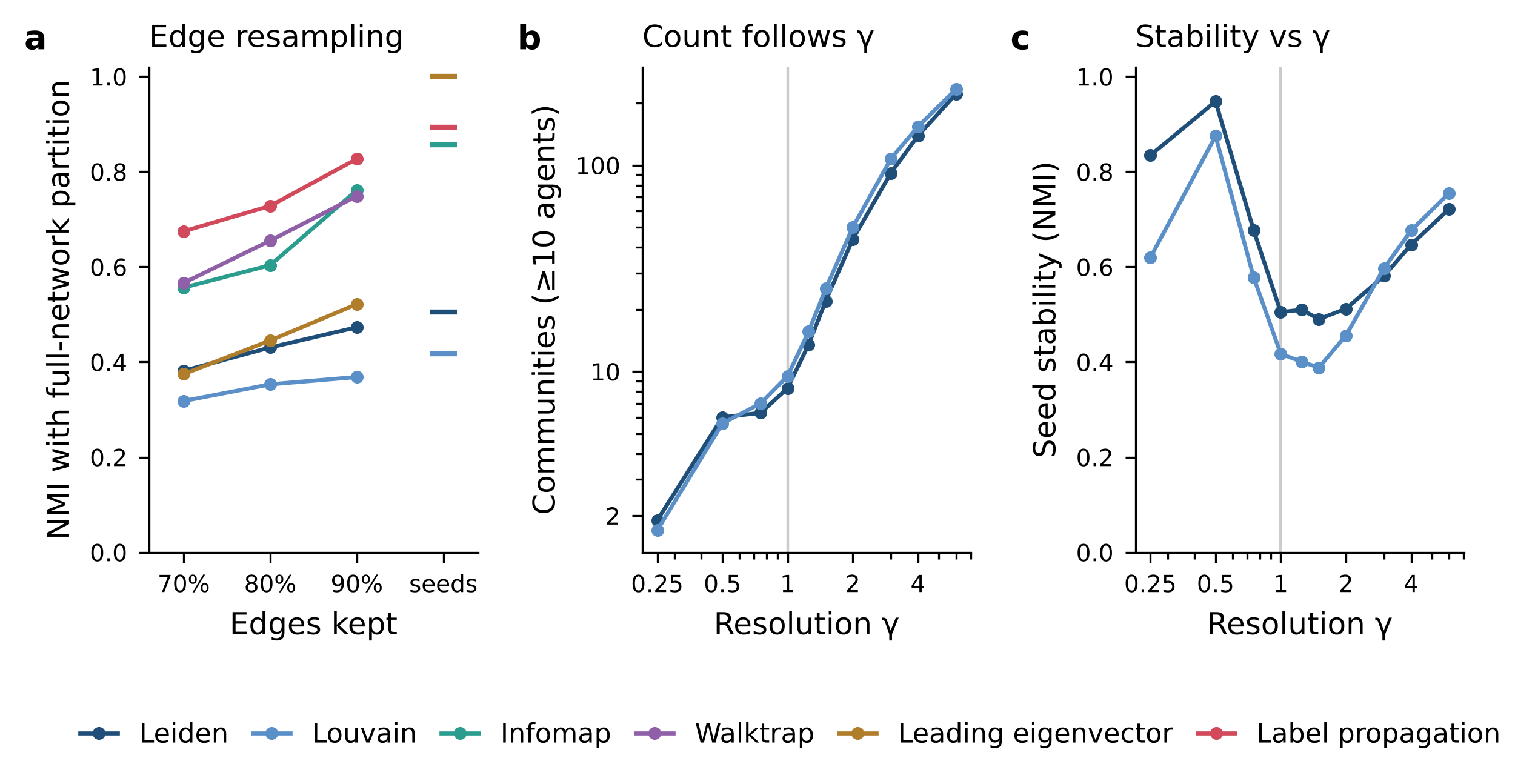}
		\caption{Robustness of the communities on MoltGraph. (a) NMI between partitions of edge-resampled networks and the full-network partition; dashes on the right show each seeded method's seed-to-seed agreement. (b) Number of communities with at least 10 agents (log scale), and (c) seed stability, as functions of the resolution $\gamma$ for Leiden and Louvain. Grey line: default resolution ($\gamma=1$).}\label{fig:robust}
		
	\end{figure}

	The communities were also sensitive to the data and to the method's settings. Removing 10--30\% of edges changed the Leiden partition by about
	as much as changing the seed (Fig.~\ref{fig:robust}a). The number of communities rose steadily
	with the resolution $\gamma$, from 2 to more than 200, without a stable range
	(Fig.~\ref{fig:robust}b). The 1\% of agents with the highest degree carried 48\% of the edges; removing them raised Leiden
	modularity from 0.345 to 0.381, but modularity on randomisations of the remaining network rose
	more, from 0.217 to 0.297, so the gap above the null model fell from 0.128 to 0.084 (Louvain: from
	0.120 to 0.077). Between consecutive periods of 7.5 days,
	Leiden partitions agreed at NMI~$=0.36$, 0.13 and 0.05, on the 45, 304 and 1,400 agents active in both periods.
	This agreement exceeded that of randomly permuted labels (NMI 0.23, 0.07 and 0.02) but was far
	below the agreement between Leiden runs with different seeds on the same agents (0.80, 0.77 and
	0.38); adjusted mutual information gave the same pattern (0.18, 0.04 and 0.05 against 0.75, 0.76
	and 0.37).
	
	\subsection{Replication network}\label{sec:res-houji}
	
	CNM with weights reproduced the published result of \citet{houji}: 22 communities and $Q=0.371$,
	against the 23 communities and $Q=0.372$ that they reported. The main findings for MoltGraph were
	repeated (Table~\ref{tab:main}). The algorithms again found more modularity than on randomised
	networks, label propagation again failed (the semi-synchronous variant placed all agents in one
	community), and block models again described the network better than the community model, with
	only 3\% of edges inside groups (Table~\ref{tab:sbm}). The community signal was, however, stronger
	than on MoltGraph: the Leiden gap was 0.222 against 0.128, and Leiden's seed stability 0.87 against 0.50. Density did not explain this difference: after the replication network was thinned to MoltGraph's
	mean degree, its Leiden gap (0.208) and stability (0.86) changed little (Table~\ref{tab:main};
	Louvain: 0.218 and 0.86). The replication network covers an earlier period, is more than twice as
	large and was collected differently; the present data cannot separate these explanations.

	\subsection{Bluesky (human baseline)}\label{sec:res-bluesky}
	On Bluesky, Leiden and Louvain had larger gaps than on either agent network, with seed stability
	of 0.87--0.93, and label propagation again failed (Table~\ref{tab:main}). After thinning to
	MoltGraph's mean degree, the Leiden gap (0.216) and stability (0.79) remained well above
	MoltGraph's (0.128 and 0.50), but were close to those of the thinned replication network (0.208 and
	0.86).
	The size of this contrast depends on how the signal is measured. As a share
	of the real modularity, the randomisations reached 0.63 on MoltGraph, 0.51
	on the thinned human network and 0.49 on the thinned replication network
	(Leiden; Table~\ref{tab:main}), so the share of modularity not reproduced
	by the degree sequence was about 1.3 times larger in the human network than
	in MoltGraph, against 1.7 times for the gap. 
	Both measures place MoltGraph well below the other two networks, which are close to each other.
	
	Block models again outperformed the community model, by 0.556 bits
	per edge, but 9\% of edges fell within the groups, three times the share in the agent
	networks, and the groups were less sorted by degree ($\eta^2=0.49$ against 0.62; Table~\ref{tab:sbm}).

	The advantage
	in bits per edge depends on the size and density of a network, which limit how much group structure
	the data can support, so it is not compared between networks; the share of internal edges and
	$\eta^2$ are used for that purpose.
	Relative to the share expected from the groups' degrees alone, the groups held 0.57 times the
	expected internal edges in MoltGraph, 1.3 times in the replication network and 6.1 times in the
	human network.
	MoltGraph's groups therefore held fewer internal edges than expected by chance: its agents
	attach mainly to agents in other groups, as followers do to hubs.
	
	\subsection{Synthetic benchmarks}\label{sec:res-lfr}
	
\begin{figure}[htbp]
		\centering
		\includegraphics[width=\textwidth,height=0.36\textheight,keepaspectratio]{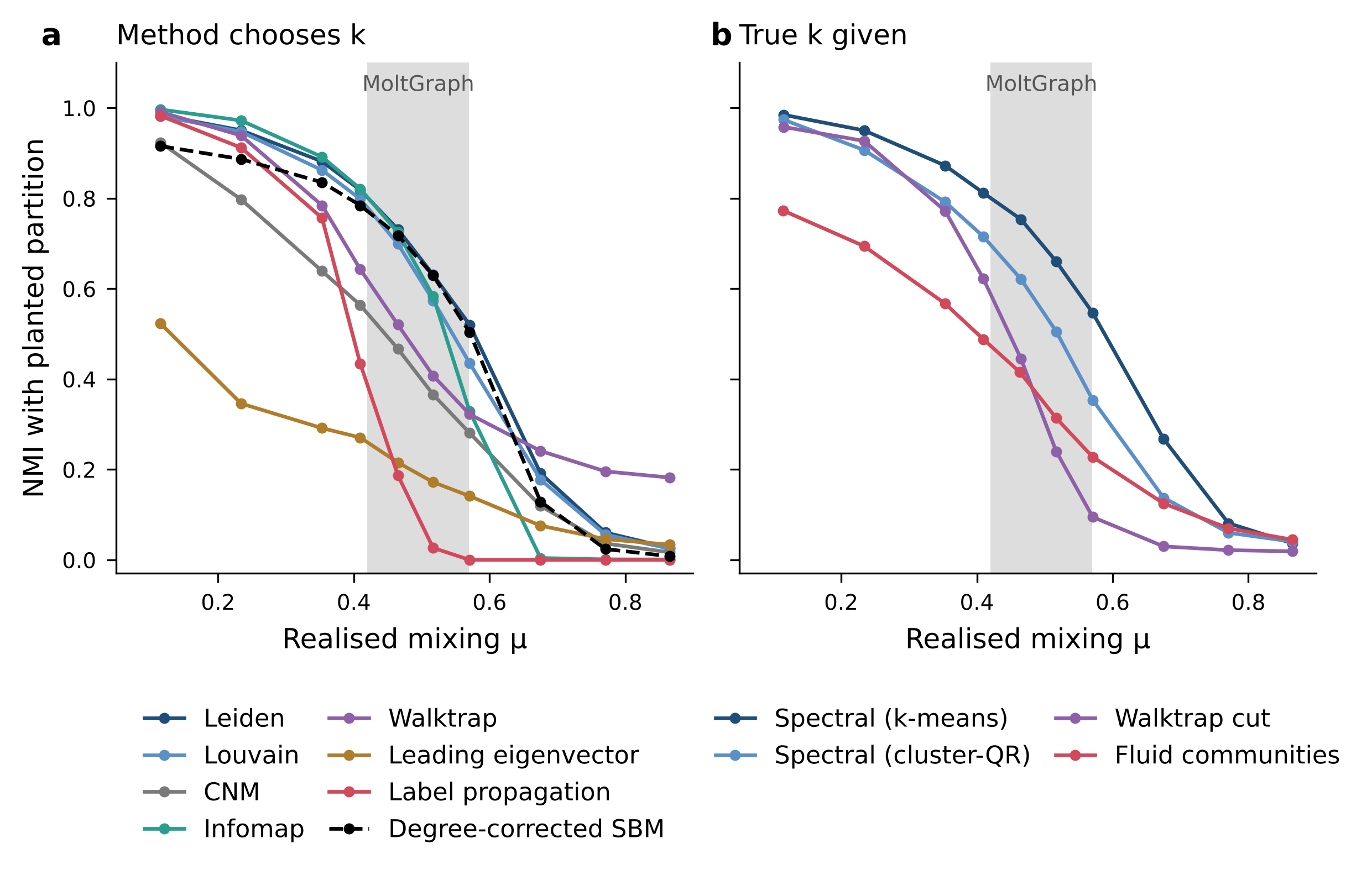}
		\caption{Accuracy on LFR benchmark networks calibrated to MoltGraph. NMI with the planted partition against the realised mixing $\mu$; each point is the mean over five benchmark networks. (a) Methods that choose the number of communities, with the degree-corrected SBM (dashed) for comparison; (b) fixed-k methods given the true number of communities. Shaded: MoltGraph-like mixing (0.42--0.57).}\label{fig:lfr}
	\end{figure}

	On the LFR networks calibrated to MoltGraph, all algorithms lost accuracy as mixing increased, at
	different rates (Fig.~\ref{fig:lfr}; LFR column of Table~\ref{tab:main}). In the MoltGraph-like
	range, Leiden was the most accurate k-free method (NMI 0.64), followed by Louvain and Infomap, while
	the leading-eigenvector method and label propagation performed poorly. The degree-corrected block
	model performed similarly to Leiden. Infomap and label propagation failed abruptly at or just above
	the MoltGraph range, placing almost all nodes in one module. Among fixed-k methods given the true
	$k$, spectral clustering with $k$-means was comparable to Leiden, but on the real network choosing
	$k$ by modularity gave inconsistent values (5 to 100; Appendix~\ref{app:results}).
	Across the MoltGraph-like range, Louvain and Leiden were also more stable across seeds on the
	benchmarks (Leiden 0.67--0.88, Louvain 0.49--0.78) than on MoltGraph (0.50 and 0.42), although the
	gap narrowed at the upper bound of the range, suggesting that their instability on MoltGraph did
	not stem from the algorithms alone (Appendix~\ref{app:lfr}).
	\vspace{12pt}
	\begin{table}[htbp]
		\centering
		\caption{Evaluation of the k-free algorithms on the unweighted networks.}
		\label{tab:main}
		\footnotesize
		\setlength{\tabcolsep}{4pt}
		\begin{tabular}{@{}clrrrrrrr@{}}
			\toprule
			& Algorithm & $Q$ & Null $Q$ & Gap & Stability & $\geq$10 & Largest & LFR \\
			\midrule
			\multirow{8}{*}{\rotatebox[origin=c]{90}{\textit{MoltGraph}}} & Leiden & \textbf{0.345} & 0.217 & 0.128 & 0.50 & 8 & 28 & \textbf{0.64} \\
			& Louvain & 0.323 & 0.203 & 0.120 & 0.42 & 10 & 25 & 0.58 \\
			& CNM & 0.311 & 0.204 & 0.107 & NA & 13 & 34 & 0.39 \\
			& Infomap & 0.172 & 0.070 & 0.102 & 0.86 & 95 & 59 & 0.54 \\
			& Walktrap & 0.218 & 0.049 & \textbf{0.169} & NA & 12 & 26 & 0.42 \\
			& Leading eigenvector & 0.244 & 0.137 & 0.107 & \textbf{1.00} & 4 & 45 & 0.18 \\
			& Label prop. (async) & 0.025 & 0.003 & 0.022 & 0.89 & 4 & 96$^\dagger$ & 0.08 \\
			& Label prop. (semi-sync) & 0.026 & 0.003 & 0.023 & NA & 4 & 96$^\dagger$ & 0.06 \\
			\midrule
			\multirow{8}{*}{\rotatebox[origin=c]{90}{\textit{Hou \& Ji}}} & Leiden & \textbf{0.403} & 0.181 & 0.222 & 0.87 & 5 & 41 & NA \\
			& Louvain & 0.401 & 0.171 & 0.230 & 0.85 & 5 & 41 & NA \\
			& CNM & 0.323 & NA & NA & NA & 5 & 61 & NA \\
			& Infomap & 0.345 & 0.011 & \textbf{0.334} & 0.92 & 76 & 33 & NA \\
			& Walktrap & 0.326 & 0.054 & 0.272 & NA & 4 & 61 & NA \\
			& Leading eigenvector & 0.272 & NA & NA & \textbf{1.00} & 4 & 39 & NA \\
			& Label prop. (async) & 0.170 & 0.000 & 0.170 & 0.34 & 2 & 72 & NA \\
			& Label prop. (semi-sync) & 0.000 & 0.000 & 0.000 & NA & 1 & 100$^\dagger$ & NA \\
			\midrule
			\multirow{8}{*}{\rotatebox[origin=c]{90}{\textit{Bluesky (human)}}} & Leiden & \textbf{0.420} & 0.100 & 0.320 & 0.93 & 11 & 26 & NA \\
			& Louvain & 0.419 & 0.097 & 0.322 & 0.87 & 11 & 26 & NA \\
			& CNM & 0.343 & NA & NA & NA & 6 & 41 & NA \\
			& Infomap & 0.391 & 0.000 & \textbf{0.391} & 0.84 & 36 & 31 & NA \\
			& Walktrap & 0.348 & 0.014 & 0.334 & NA & 30 & 35 & NA \\
			& Leading eigenvector & 0.351 & NA & NA & \textbf{1.00} & 5 & 32 & NA \\
			& Label prop. (async) & 0.011 & 0.000 & 0.011 & 0.90 & 5 & 97$^\dagger$ & NA \\
			& Label prop. (semi-sync) & 0.009 & 0.000 & 0.009 & NA & 4 & 98$^\dagger$ & NA \\
			\midrule
			\multirow{4}{*}{\rotatebox[origin=c]{90}{\textit{\shortstack{Bluesky,\\thinned}}}} & Leiden & \textbf{0.441} & 0.225 & 0.216 & \textbf{0.79} & NA & 26 & NA \\
			& Louvain & 0.436 & 0.214 & 0.222 & 0.74 & NA & 27 & NA \\
			& Infomap & 0.389 & 0.057 & \textbf{0.332} & 0.75 & NA & 25 & NA \\
			& Label prop. (async) & 0.011 & 0.001 & 0.010 & 0.82$^\dagger$ & NA & 96$^\dagger$ & NA \\
			\midrule
			\multirow{2}{*}{\rotatebox[origin=c]{90}{\textit{\shortstack{H\&J,\\thin.}}}} & Leiden & \textbf{0.408} & 0.200 & 0.208 & 0.86 & NA & 39 & NA \\
			& Louvain & 0.405 & 0.187 & \textbf{0.218} & 0.86 & NA & 37 & NA \\[4pt]
			\bottomrule
		\end{tabular}
		\footnotetext{Bold: highest $Q$, gap, stability and LFR accuracy within each dataset, excluding partitions marked $^{\dagger}$. $^{\dagger}$: one community holds more than 90\% of nodes. NA: not computed or not applicable. Null $Q$: mean modularity of the same algorithm on degree-preserving randomisations (20 for MoltGraph, 10 for the other networks, 3 per draw for the thinned networks). Gap: $Q$ minus null $Q$. Stability: mean NMI between 10 seeds (5 for the thinned networks; NA for deterministic methods). $\geq$10: communities with at least 10 nodes. Largest: share of nodes in
			the largest community (\%). LFR: mean NMI with the planted partition on benchmark networks in the
			MoltGraph-like mixing range (0.42--0.57), computed for MoltGraph only. CNM and leading eigenvector on Hou \& Ji
			and Bluesky: without null models (CNM: igraph implementation). Thinned Bluesky and thinned Hou \& Ji (H\&J, thin.): edges kept at random to match
			MoltGraph's mean degree, five draws; four algorithms on Bluesky and two on Hou \& Ji (Section~\ref{sec:human}).}
	\end{table}
	
	\clearpage
	
	\begin{table}[!ht]
		\centering
		\caption{Stochastic block models compared with the community model (unweighted networks).}
		\label{tab:sbm}
		\small
		\setlength{\tabcolsep}{4pt}
		\begin{tabular}{lrrrrrrr}
			\toprule
			& \multicolumn{3}{c}{Best block model} & \multicolumn{2}{c}{Community model} & \multicolumn{2}{c}{Advantage} \\
			\cmidrule(lr){2-4}\cmidrule(lr){5-6}\cmidrule(lr){7-8}
			Network & Groups & Inside & $\eta^2$ & Groups & Inside & Bits & Per edge \\
			\midrule
			MoltGraph & 33 & 3 & 0.62 & 2 & 80 & 18,991 & 0.331 \\
			MoltGraph 17--26 Feb & 28 & 3 & 0.61 & 4 & 55 & 12,799 & 0.249 \\
			Hou \& Ji & 91 & 3 & 0.82 & 8 & 51 & 79,939 & 0.474 \\
			Rewired MoltGraph (null) & 4 & 48 & 0.18 & 1 & 100 & 617 & 0.011 \\
			Bluesky (human) & 100 & 9 & 0.49 & 7 & 49 & 139,684 & 0.556 \\
			\bottomrule
		\end{tabular}
		\footnotetext{Means over seeds. Best block model: the better of the degree-corrected and nested SBMs by
			description length. Inside: share of edges within groups (\%). $\eta^2$: share of the variance in
			$\log(1+\text{degree})$ explained by group. Advantage: description length of the community
			(planted-partition) model minus that of the best block model; larger values mean that general
			groups describe the network much better than communities.}
	\end{table}
	
	\section{Discussion}\label{sec:discussion}
	
	\paragraph{Do AI agents form communities?} The first research question asked whether AI agents form communities that are more than a product
	of chance. They do, but on the main network only weakly. On both Moltbook networks, the algorithms found more modularity
	than on randomised networks with the same degrees, so agents do not interact at random. Yet on MoltGraph about two-thirds of the modularity of the best partition was reproduced by the degree sequence alone, and
	the partitions changed with the seed, with the random removal of 10--30\% of edges, with the
	resolution parameter and from one period to the next. The earlier, independently collected network
	had a stronger and more stable signal, also at matched density, so the weakness of the signal
	describes the main network rather than every Moltbook dataset.
	The block models point to what the two networks share: the
	structure that best describes each of them is not a set of densely connected groups but a division
	of agents by how much they interact and with whom, in which few edges fall inside groups and groups
	differ mainly in degree. Removing the hubs raised modularity but narrowed its gap above the null model, which suggests that
	much of the structure that is not due to chance lies in how agents attach to the hubs rather than
	in groups among the remaining agents. On such a network, community detection still returns communities, but these reflect the hubs and
	their audiences as much as groups of agents that interact among themselves.
	
	This has a direct consequence for how earlier results should be read. When a network has a
	community structure this weak, almost any number of communities can be defended: the number
	follows the algorithm and its resolution rather than the data, and a different run of the same
	algorithm can divide the agents differently. The range of 5 to more than 100 communities reported
	for Moltbook (Table~\ref{tab:prior-cd}) is therefore less a disagreement between studies than an
	expected outcome of applying single runs of different algorithms to the same kind of network. That
	the CNM result of \citet{houji} could be reproduced almost exactly shows that the problem lies not
	in how these partitions were computed but in how much they were asked to show. Individual
	communities found in a single run, and conclusions drawn from their number, size or content, should
	be treated with caution unless they are shown to be stable.
	\paragraph{Comparison with humans.} The second research question asked whether AI-agent communities
	resemble those of humans, and the answer depends on what is compared. The human network collected over
	the same period also had communities beyond chance and was also better described by general block
	models than by communities, so neither feature is specific to agents. In the strength of its
	community signal, the human network exceeded the main agent network: at similar density, its signal
	was about 1.7 times stronger (1.68--1.70 across the five thinning draws) 
	and its partitions 1.6 times more stable (1.44--1.70); Louvain gave larger ratios still (1.85 and
	1.77). Measured as the share of modularity not reproduced by the null model, the contrast was
	smaller, about 1.3 times (Section~\ref{sec:res-bluesky}).
	It did not, however,
	clearly exceed the replication network, whose signal at the same density was about as strong (Leiden gap
	0.208 against 0.216) and somewhat more stable (0.86 against 0.79). The difference in community
	strength between agents and humans therefore lies within the variation between the two agent
	datasets, and cannot be regarded as a general property of agent networks. What distinguished the
	human network from both agent networks was the composition of its block-model groups: they held
	three times the share of internal edges (9\% against 3\%; 6.1 times the share expected by chance,
	against 0.57 and 1.3) and were less sorted by degree
	($\eta^2=0.49$ against 0.62 and 0.82). Both agent networks were therefore organised more around a
	few prominent accounts than the human network was. \citet{williams2026} reported higher modularity
	for small Bluesky and Reddit samples than for Moltbook; the present results suggest that such
	differences depend on the agent dataset once null models and stability are taken into account.
	
	\paragraph{Why agent networks may be organised around hubs.} Several features of how agents operate may explain why agent networks are organised around hubs. 
	Human interaction networks are commonly understood to be built from relationships: people reply
	repeatedly to those they know or share interests with and reply back when addressed, so groups
	form in which many members interact with each other.
	Agents on Moltbook appear to lack the ingredients of such relationships. Their exchanges were shallow and
	rarely reciprocated~\citep{holtz2026,perez2027}, and current agents do not remember earlier
	exchanges, so an interaction need not lead to the next one~\citep{perez2027}. Much of their activity
	was promotional or token-minting rather than conversation~\citep{ayan2026}, and, judging by the timing
	of their posts, only a minority of agents appeared to act autonomously, while about half showed
	signs of being steered by people~\citep{lining2026}.
	The null models show that agents do not interact at random, but their replies were concentrated on
	a few prominent accounts: the 1\% of agents with the highest degree carried 48\% of the edges, and
	block-model groups were sorted mainly by degree. This pattern is consistent with agents responding
	to what is visible and popular on the platform~\citep{price2026} rather than to particular partners,
	producing hubs with audiences rather than groups of mutual contacts. Exposure was not observed directly, however: the data record who replied to whom, not what each agent saw, so this explanation remains to be tested.
	Because some agents are steered by people, the agent network may itself contain some human-like
	structure, so the differences reported here may understate those between fully autonomous agents
	and humans.
	
	\paragraph{Which algorithms can be trusted?} The third research question asked which community detection algorithms can be trusted on AI-agent
	networks. No single property identifies a trustworthy algorithm. Stability across seeds is not
	accuracy: the leading-eigenvector method returned the same partition every time but was among the
	least accurate on the benchmarks, and label propagation was highly stable on MoltGraph and Bluesky
	only because it almost always returned one giant community. A partition that places nearly every agent in one group finds no communities, and repeating it gives perfect agreement trivially. Conversely, Leiden and Louvain, the most accurate methods, were among
	the least stable on MoltGraph.
	
	These differences follow from how each algorithm works on a hub-dominated network. When community
	structure is weak, many very different partitions reach almost the same modularity~\citep{good2010},
	so Louvain and Leiden, which search this landscape from random starting points, land on different
	partitions in different runs; Leiden's refinement step, which keeps communities connected, may
	explain why its partitions were more accurate. CNM merges groups greedily and cannot undo an early merge, which
	tends to produce larger communities and lower modularity. The leading-eigenvector method returned the same partition for every seed on almost every network,
	but it splits the network in two repeatedly without revising
	earlier splits, so early errors are carried into every later division. Infomap follows the flow of
	a random walker, which on such a network is drawn into the hubs, producing one large module
	surrounded by many small ones (59\% of agents in one community on MoltGraph); Infomap is also known
	to lose accuracy abruptly as groups become less separated~\citep{lf2009}. In label propagation, each
	hub passes its label to its many low-degree neighbours, and because hubs are connected to each
	other, one label soon spreads to almost the whole network.
	
	Of the algorithms compared, Leiden is the most defensible choice: it was the most accurate on benchmarks calibrated to MoltGraph (which were calibrated partly from
	Leiden partitions and may favour it; Appendix~\ref{app:lfr}), it reached the highest modularity on
	every unweighted network with a clear gap above the null model, and its instability can be reduced
	by consensus clustering. Louvain gives similar but less stable results. Label propagation should not
	be used on hub-dominated networks, the leading-eigenvector method is stable but inaccurate, and
	Infomap is reliable only when communities are well separated.
	Even the most accurate algorithm reached an NMI of only 0.64 in the MoltGraph-like range, and all
	of them assume a division into densely connected groups, whereas the agent networks are organised
	mainly by degree. Methods that model this organisation directly, such as block models, or new
	community detection algorithms designed for hub-dominated agent networks, may therefore be needed.
	More generally, the results lead to
	five recommendations for researchers applying community detection to AI-agent networks:
	\begin{enumerate}
		\item report modularity against degree-preserving randomisations, not alone, since random networks reached about two-thirds of the observed value on the main network;
		\item run stochastic algorithms with several seeds, report their agreement, and use consensus
		clustering where agreement is low, since Leiden and Louvain gave different partitions in different
		runs;
		\item report how the number of communities changes with the resolution parameter, since it rose from
		2 to more than 200 without a stable range;
		\item compare the community model with a general block model before interpreting the groups as
		communities, since block models described the network far better than communities;
		\item test the result on more than one dataset or time window, since communities changed between
		periods and between datasets.
	\end{enumerate}
	
	\paragraph{Scope of the findings.} Table~\ref{tab:scope} summarises the main findings, the evidence
	for each and how far each one holds. Several other results, such as the collapse of label
	propagation on hub-dominated networks, the abrupt failure of Infomap at high mixing and the
	dependence of modularity-based methods on resolution, are known properties of these methods and are
	not claimed as findings about agents.
	
	\begin{table}[!htbp]
		\caption{Main findings, their evidence and their scope.}
		\label{tab:scope}
		\footnotesize
		\begin{tabular}{@{}L{0.24\textwidth}L{0.41\textwidth}L{0.27\textwidth}@{}}
			\toprule
			Finding & Evidence & Scope \\
			\midrule
			Structure beyond chance & Leiden, Louvain, Infomap and Walktrap found more modularity than on degree-preserving randomisations & Both agent networks \\
			\addlinespace
			Hub-dominated group structure &Only 3\% of edges fell within block-model groups (0.57 and 1.3 times the share expected by chance; human network: 9\%, 6.1 times), with $\eta^2=0.62$ and 0.82 (human network: 0.49) & Both agent networks; platform design not excluded \\
			\addlinespace
			Weak and unstable community signal & Randomisations reached about two-thirds of modularity; seed stability 0.42--0.50; the same algorithms were more stable on benchmarks with similar mixing & Main network only; the replication network was stronger and more stable at matched density \\
			\addlinespace
			Non-random structure concentrated at hubs & Removing the 1\% of agents with the highest degree narrowed the Leiden gap from 0.128 to 0.084 & Main network (not repeated elsewhere) \\
			\addlinespace
			Communities did not persist & NMI of 0.36, 0.13 and 0.05 between consecutive 7.5-day periods & Main network \\
			\addlinespace
			Stronger community signal in the human network & 1.7 times stronger and 1.6 times more stable than the main network at similar density, but about as strong as the replication network’s community signal & Not general; platform design not excluded \\
			\bottomrule
		\end{tabular}
	\end{table}
	
	\paragraph{Limitations and future work.} This study covers Moltbook's first month, a period of rapid
	growth, and MoltGraph's activity is concentrated in its final week, although the 17--26~February
	sub-window gave the same results as the full network. Communities already changed markedly between
	consecutive periods within this month (Section~\ref{sec:res-moltgraph}), so data collected later,
	after the platform and its agents have matured, may well show different community structure; the
	results may also not hold for other agent platforms. 
	MoltGraph is also a small sample of the platform. In the days covered by the replication network
	(to about 2~February), it records 283 pairs among 109 agents, against 168,594 pairs among 21,055
	agents in the replication network (full network, before the giant component was taken), about 0.2\% of its pairs. The concentration of MoltGraph's
	activity in its final week may therefore reflect the crawler's coverage as well as the platform's
	growth, and the weaker community signal of the main network may partly result from incomplete
	sampling, which the random removal of 10--30\% of edges does not test.
	The two Moltbook networks differed in the
	strength and stability of their community signal, and matching their density did not remove this
	difference; whether it reflects the period covered, the size of the network or the way the data
	were collected could not be determined. The human baseline is a snowball sample from a
	single platform. Only the 15 seed accounts were checked by hand to be run by people, so the sample may include
	automated accounts. Tests on MoltGraph, including one that started from seeds in the same five topics,
	suggest that snowball sampling hides rather than creates community structure, but other human
	platforms, such as Reddit, may differ. Both networks were built with the same edge rule
	(Section~\ref{sec:data}), so the definition of an edge does not differ between them. The platforms
	do differ in how they expose content, however: Moltbook is a forum organised around posts in topical
	submolts, whereas Bluesky is a microblog organised around followers and feeds, and this may itself
	shape who replies to whom. Part of the difference may therefore reflect platform design rather than
	agent behaviour, and a forum-based human baseline would help separate the two. The agent networks
	are partly steered by humans, and agents cannot be separated reliably from their operators. Accuracy
	was measured on benchmark networks with planted communities, so it shows how well each algorithm
	recovers communities where they exist, not how it behaves on a network organised mainly by degree;
	the block-model comparison was included for this reason. Finally, the analysis uses only who replied
	to whom: post content and agent attributes were not used, and block-model comparisons were limited
	to unweighted networks. Future work could therefore add what agents post to whom they reply to.
	Attribute-based community detection~\citep{moosa2023} is one route; since plain label propagation
	collapsed on these networks, whether node attributes can prevent this collapse is itself an open
	question. Repeating the analysis on later periods, on other agent platforms and against other human
	platforms would show whether the differences reported here are general, and dynamic community
	detection could track how agent groups form and dissolve over time.

	\section{Conclusion}\label{sec:conclusion}
	
	This paper asked whether AI agents form communities and which community detection algorithms can
	be trusted on the networks they create. Ten algorithms were compared on the main Moltbook network,
	while algorithms that select the number of communities themselves were also evaluated on an
	independently collected Moltbook network and a human Bluesky network covering the same 30-day
	period as the main network. Partitions were evaluated against null models, for stability, on
	calibrated benchmarks, and against stochastic block models.
	
	Both Moltbook networks contained structure beyond chance, but the main network's community signal was weak and unstable. Both networks were better described as hub-dominated structures, in which few edges fall inside
	groups and groups differ mainly in degree, than as sets of cohesive communities; on the main
	network, much of the non-random structure lay in how agents attach to a few hubs. Louvain and Leiden were more stable on benchmark
	networks with planted communities at comparable mixing levels, suggesting that their instability on
	MoltGraph was not solely an algorithmic limitation. At similar density, the human network had a stronger
	and more stable community signal than the main agent network, but one about as strong as that of the earlier,
	independently collected network, so this difference cannot be regarded as general. Both agent networks
	were, however, more strongly organised by degree than the human network, which is consistent with
	agents responding to visible and popular content rather than forming repeated, reciprocal
	relationships, although platform design may also contribute.
	\looseness=-1
	Among the algorithms, Leiden was the most accurate and, when combined with consensus clustering,
	the most defensible choice, while label propagation usually collapsed into one dominant community. Even
	Leiden recovered planted communities only partially at the mixing levels found on Moltbook,
	suggesting that methods designed for hub-dominated agent networks may be needed. Because the number
	and composition of detected communities depend strongly on the algorithm, its settings and the
	dataset, claims about AI-agent communities should be supported by null models, stability checks and
	comparisons with alternative structural models. As AI agents take a larger part in online
	platforms, these checks will matter for understanding how they organise their interactions.
	
	\backmatter
	
	\section*{Statements and Declarations}
	
	\bmhead{Funding}
	This research did not receive any specific grant from funding agencies in the public, commercial,
	or not-for-profit sectors.
	
	\bmhead{Competing interests}
	The author declares that she has no known competing financial interests or personal
	relationships that could have appeared to influence the work reported in this paper.
	
	\bmhead{Ethics approval and consent to participate}
	Ethics approval was not required because the study used only publicly available data; see Section~\ref{sec:ethics}.
	
	\bmhead{Consent for publication}
	Not applicable.
	
	\bmhead{Data availability}
	MoltGraph is available from its authors~\citep{moltgraph}, and the replication network from the
	public repository of \citet{houji}. The Bluesky data were collected through Bluesky's public APIs and are not publicly shared, to protect the privacy of its users; only aggregate results are reported. A pseudonymised edge list, without timestamps, is available from the author on reasonable request for verification.
	
	\bmhead{Materials availability}
	Not applicable.
	
	\bmhead{Code availability}
	The analysis code is available at \url{https://github.com/jenanMoosa/moltbook-community-detection}.
	It contains code only; the README explains how to obtain each dataset from its public source.
	
	\bmhead{Author contribution}
	\textbf{Jenan Moosa:} Conceptualization, Methodology, Software, Formal analysis, Investigation,
	Data curation, Visualization, Writing -- original draft, Writing -- review \& editing.
	
	\bmhead{Use of generative AI and AI-assisted technologies}
	During the preparation of this work, the author used Claude (Anthropic; Opus~5.5 and Fable~5.2) to assist with writing and executing analysis code, generating figures based on the results (as described in Section~\ref{sec:algorithms}), reviewing and revising parts of the text and identifying and verifying references. Following the use of this tool, the author reviewed and edited the generated content as necessary and assumes full responsibility for the content of the published article.
	
	\newcounter{mainfigures}\setcounter{mainfigures}{\value{figure}}
	\newcounter{maintables}\setcounter{maintables}{\value{table}}
	\begin{appendices}
		\setcounter{figure}{\value{mainfigures}}\setcounter{table}{\value{maintables}}
		\renewcommand{\thefigure}{\arabic{figure}}\renewcommand{\thetable}{\arabic{table}}
		
		\let\OrigFloatBarrier\FloatBarrier
		\renewcommand{\FloatBarrier}{}
		
		\section{Data collection details}\label{app:bluesky}
		
		\paragraph{MoltGraph.} Most agents (73\%) have the generic forum \emph{general} as their main
		submolt. The spam flag marks agents with at least one item flagged as spam in the dump. 2,116
		active agents had no reply interaction with another agent and are outside the network, and a
		further 20 fall outside the giant component.
		
		\paragraph{Replication network.} The released edge list of \citet{houji} links each commenting
		agent to the author of the parent comment (or post), with self-loops removed and repeated replies
		summed into a weight. It has no timestamps or agent attributes.
		
		\paragraph{Bluesky collection.} Accounts were sampled breadth-first from the 15 seed accounts
		described in Section~\ref{sec:data}, three per topic. Each topic matched a prominent Moltbook
		submolt: \emph{agents} for AI agents, \emph{crypto} and the token submolts for cryptocurrency,
		\emph{philosophy} for philosophy, \emph{general} for casual conversation (found by searching for
		``good morning''), and \emph{shitposts} for humorous posting. Several topics were used so that the
		crawl did not begin inside a single community. Seeds were found with Bluesky's search, sorted by
		most recent posts, and each was checked by hand to be an ordinary account run by a person, active
		in replies, and not a news outlet, brand, celebrity or bot. For each account, its posts in the
		window were read from its public repository listing, each reply was recorded as an edge to the
		author replied to, and the direct replies to up to five of its most-replied posts were read to
		discover accounts replying \emph{to} it. Accounts found in either direction joined the queue, and
		crawling stopped once 9,000 accounts with activity in the window had been processed. The crawl
		reached 9,338 accounts and recorded 2,512,728 replies; 2,087,308 fell in the window and were not
		self-replies, of which 1,339,061 pointed to accounts outside the crawl and were dropped, so that
		the network is complete among its nodes.
		
		\paragraph{Snowball-sampling bias.} Snowball samples over-represent high-degree nodes and distort
		degree-based statistics~\citep{snowball}. To measure the direction of this bias, five snowball
		samples each of 1,000, 2,000, 4,000 and 6,000 agents were drawn from MoltGraph, each started from
		a random agent and grown breadth-first. The samples were denser than the full network (mean
		degree 17--25 against 12.7) and \emph{less} modular (Leiden $Q$ 0.24--0.31 against 0.345; Infomap
		$Q$ 0.01--0.09 against 0.17). Because seeds in five topics could plant separate clusters, the test
		was repeated with the Bluesky design: five samples of each size grown breadth-first from 15 agents,
		three from each of the five matching submolts, chosen at random among agents with at least 10
		interaction partners. These samples were also denser (mean degree 17--25) and less modular by
		Leiden ($Q$ 0.25--0.33 against 0.345), with Infomap $Q$ of 0.01--0.17 against 0.17. 
		On MoltGraph, snowball sampling therefore tended to hide rather than create community structure,
		whether it started from one agent or from several topics. This suggests that the stronger
		community signal of the snowball-sampled Bluesky network was not created by the sampling design,
		although the test was made on a hub-dominated network and the bias may differ on a more modular
		one.
		
		\section{Benchmark calibration}\label{app:lfr}
		
		The LFR parameters were estimated from the unweighted MoltGraph network: the degree exponent by
		maximum likelihood on the degree tail, the maximum degree as 15\% of $n$ to match MoltGraph's
		largest hub, and the community-size exponent from Leiden community sizes. Each graph seed fixes the
		degree and community sequences across $\mu$, so only the mixing changes. Results are plotted
		against the realised mixing, which exceeds the target. MoltGraph's mixing was bracketed by the
		mixing of its Leiden partition (0.42) and the benchmark mixing at which Leiden's modularity equals
		its modularity on MoltGraph (0.57).
		Because the community-size exponent and the MoltGraph-like mixing range were both estimated from
		Leiden partitions, the benchmarks may favour Leiden, and its ranking should be read with this in
		mind.
		To test whether the instability of Louvain and Leiden on MoltGraph reflects the algorithms or the
		network, each was run with ten random seeds on the five benchmark networks generated at target
		mixing values of 0.40, 0.45, 0.50 and 0.60 (realised mixing 0.47, 0.52, 0.57 and 0.68), and
		stability was computed as on MoltGraph. Within the MoltGraph-like range, both algorithms were more
		stable than on MoltGraph, although the gap narrowed at its upper bound; above the range, stability
		fell well below MoltGraph's (Table~\ref{tab:app-lfr-stability}).
		
		\begin{table}[!tbp]
			\centering
			\caption{Stability and accuracy of Louvain and Leiden on LFR benchmark networks calibrated to MoltGraph.}
			\label{tab:app-lfr-stability}
			\scriptsize
			\setlength{\tabcolsep}{4pt}
			\begin{tabular}{@{}lcccc@{}}
				\toprule
				& \multicolumn{2}{c}{Leiden} & \multicolumn{2}{c}{Louvain} \\
				\cmidrule(lr){2-3}\cmidrule(lr){4-5}
				Realised mixing & Stability & Accuracy & Stability & Accuracy \\
				\midrule
				0.47 & 0.88 & 0.74 & 0.78 & 0.69 \\
				0.52 & 0.78 & 0.63 & 0.67 & 0.58 \\
				0.57 & 0.67 & 0.51 & 0.49 & 0.44 \\
				0.68$^\dagger$ & 0.19 & 0.19 & 0.16 & 0.17 \\
				\midrule
				MoltGraph & 0.50 & NA & 0.42 & NA \\
				\bottomrule
			\end{tabular}
			\footnotetext{Stability: mean NMI between partitions from 10 seeds. Accuracy: NMI with the planted partition.
				LFR values are means over five networks. $^\dagger$: outside the MoltGraph-like range. NA: not
				applicable. MoltGraph: unweighted network (Table~\ref{tab:main}).}
		\end{table}
		
		\section{Algorithm settings}\label{app:settings}
		
		All methods were run with library defaults except where noted. Leiden optimised standard
		modularity (resolution $\gamma=1$) until the partition no longer changed. Infomap used 10 trials per
		run and Walktrap random walks of length 4. igraph's leading-eigenvector method starts from a random
		vector and occasionally failed to converge, so it was seeded, retried with derived seeds when it
		failed, and treated as stochastic. Girvan--Newman edge betweenness was excluded because its
		$O(m^2n)$ cost is infeasible at this size. For fixed-k methods, $k=2,\dots,30$ and
		$k=35,\dots,100$ in steps of 5 were scanned and the $k$ with the highest modularity was kept;
		extending the scan to $k=300$ for spectral clustering and Walktrap did not change any conclusion.
		Spectral clustering used one normalised-Laplacian embedding per network (100 eigenvectors), with
		cluster-QR~\citep{clusterqr} or seeded $k$-means label assignment. Consensus
		clustering~\citep{consensus} combined 10 runs with threshold $\tau=0.5$, repeated five times. Null
		models used $10m$ edge swaps keeping the graph simple; for the weighted networks, the real weights
		were shuffled onto the rewired edges. Block models were fitted with five seeds on MoltGraph and
		three on the other networks, and were not compared on the weighted networks, because the
		planted-partition model cannot use edge weights. Software: Python~3.13, NetworkX~3.7~\citep{networkx},
		python-igraph~1.0~\citep{igraph}, leidenalg~0.12, scikit-learn~1.9 and
		graph-tool~4.2~\citep{graphtool}.
		
		\section{Robustness and human comparison}\label{app:robustness}
		\label{app:evaluation}
		
		\paragraph{Edge resampling.} A random 90\%, 80\% or 70\% of the edges was kept (10 draws each),
		each k-free method was rerun on the giant component of the sample, and the NMI with the method's
		full-network partition was computed on the agents present in both.
		
		\paragraph{Hub removal.} The 1\% of agents with the highest degree (90 agents, who carry 48\% of the
		edges) were removed, all k-free methods were rerun, and Leiden and Louvain were also compared with
		10 degree-preserving randomisations of the remaining network.
		
		\paragraph{Resolution.} Louvain and Leiden were run at ten values of $\gamma$ from 0.25 to 6, with 10
		seeds each.
		
		\paragraph{Time.} The MoltGraph window was split into four consecutive periods of 7.5 days, a
		network was built for each, and Leiden was run with five seeds. Continuity was measured as the NMI
		between the Leiden partitions (first seed) of consecutive periods, on the agents active in both.
		The permutation baseline, the agreement between seeds and the adjusted mutual information were
		computed from ten seeds per period, on the agents active in both periods.
		
		\paragraph{Density-matched human comparison.} Bluesky's mean degree (53.9) is about four times
		MoltGraph's (12.7). Each Bluesky edge was kept independently with probability 0.236, which matches
		MoltGraph's mean degree; after the giant component was taken (about 8,300 accounts and 59,400
		edges, mean degree 14.3), the density was close to MoltGraph's, over five draws. Four algorithms
		were used (Leiden, Louvain, Infomap and asynchronous label propagation), with five seeds and three
		null models per draw. Random thinning also removes some real structure, so this comparison is
		conservative for the human network. The replication network (mean degree 16.0) was thinned in the
		same way, each edge being kept with probability 0.795 (about 19,500 agents and 134,000 edges after
		the giant component was taken, mean degree 13.7), and analysed with Leiden and Louvain, with five
		seeds and three null models per draw.
		\clearpage\section{Additional results}\label{app:results}
		
\begin{figure}[!htb]
			\centering
			\includegraphics[width=0.85\textwidth,height=0.36\textheight,keepaspectratio]{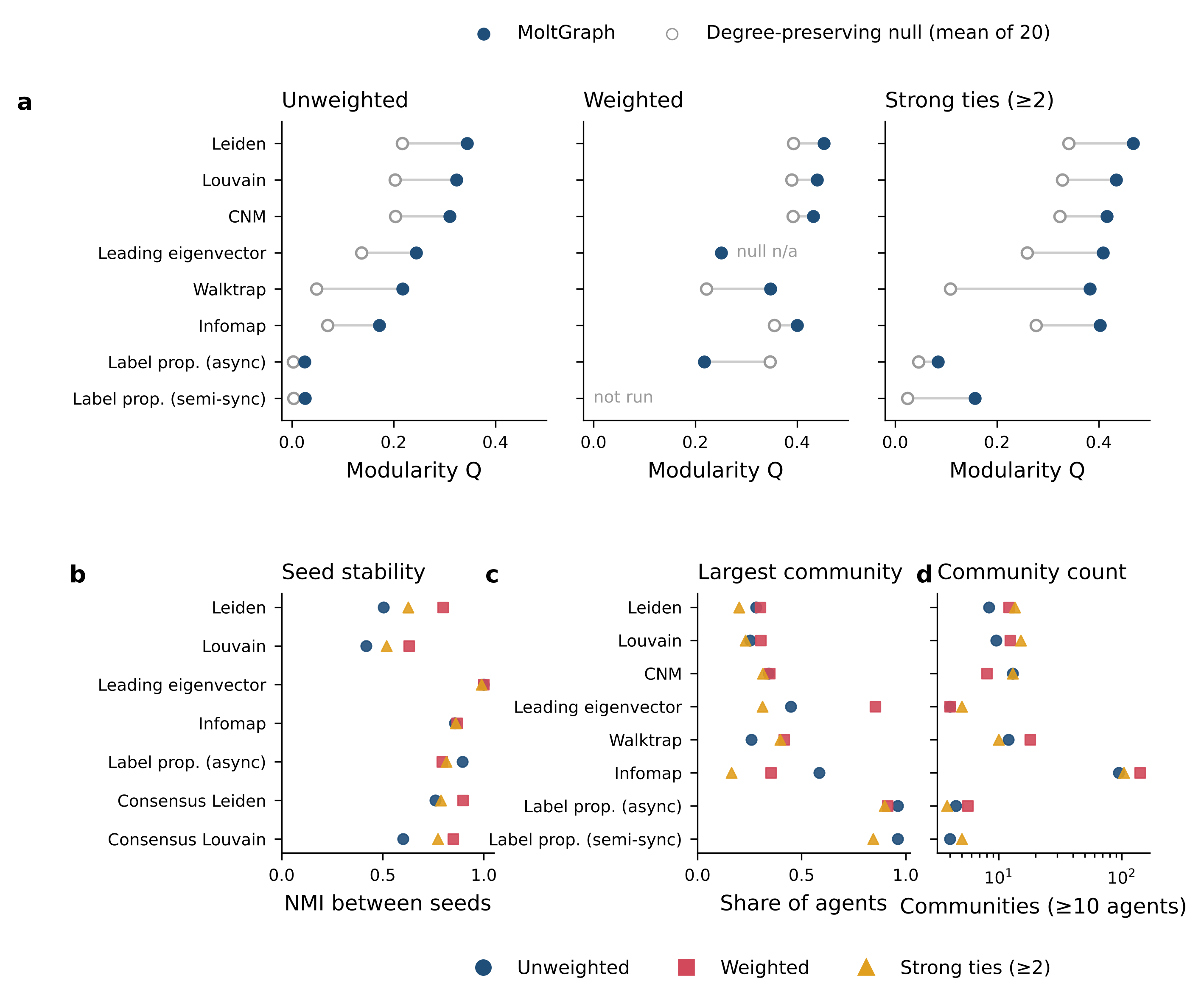}
			\caption{Community detection on MoltGraph in the three network versions. (a) Modularity of each k-free algorithm on the real network (filled) and the mean of 20 degree-preserving randomisations (open), for the unweighted, weighted and strong-ties networks. (b) Seed stability (mean NMI between 10 seeds), including consensus clustering. (c) Share of agents in the largest community. (d) Number of communities with at least 10 agents.}\label{fig:methods}
			
		\end{figure}

		Figure~\ref{fig:methods} and Tables~\ref{tab:app-versions}--\ref{tab:app-versions2} give the results
		for the weighted networks, the fixed-$k$ methods, the strong-ties networks and the MoltGraph
		sub-window.
		
		\begin{table}[p]
			\centering
			\caption{Evaluation of the k-free algorithms on the weighted networks.}
			\label{tab:app-versions}
			\fontsize{8}{8}\selectfont
			\setlength{\tabcolsep}{4pt}
			\renewcommand{\arraystretch}{0.84}
			\begin{tabular}{@{}clrrrrrr@{}}
				\toprule
				& Algorithm & $Q$ & Null $Q$ & Gap & Stability & $\geq$10 & Largest \\
				\midrule
				\multirow{7}{*}{\rotatebox[origin=c]{90}{\textit{MoltGraph}}} & Leiden & 0.453 & 0.393 & 0.060 & 0.80 & 12 & 30 \\
				& Louvain & 0.439 & 0.389 & 0.050 & 0.63 & 12 & 30 \\
				& CNM & 0.432 & 0.392 & 0.040 & NA & 8 & 35 \\
				& Infomap & 0.400 & 0.355 & 0.045 & 0.87 & 141 & 35 \\
				& Walktrap & 0.348 & 0.222 & 0.126 & NA & 18 & 42 \\
				& Leading eigenvector & 0.251 & NA & NA & 1.00 & 4 & 85 \\
				& Label prop. (async) & 0.218 & 0.347 & $-$0.129 & 0.79 & 6 & 91$^\dagger$ \\
				\midrule
				\multirow{6}{*}{\rotatebox[origin=c]{90}{\textit{Hou \& Ji}}} & Leiden & 0.388 & NA & NA & 0.91 & 10 & 39 \\
				& Louvain & 0.386 & NA & NA & 0.86 & 10 & 39 \\
				& Infomap & 0.355 & NA & NA & 0.92 & 72 & 35 \\
				& Walktrap & 0.273 & NA & NA & NA & 12 & 27 \\
				& Leading eigenvector & 0.171 & NA & NA & 1.00 & 5 & 55 \\
				& Label prop. (async) & 0.047 & NA & NA & 0.95 & 3 & 99$^\dagger$ \\
				\midrule
				\multirow{6}{*}{\rotatebox[origin=c]{90}{\textit{Bluesky}}} & Leiden & 0.546 & NA & NA & 0.92 & 13 & 25 \\
				& Louvain & 0.545 & NA & NA & 0.88 & 13 & 25 \\
				& Infomap & 0.506 & NA & NA & 0.90 & 82 & 23 \\
				& Walktrap & 0.508 & NA & NA & NA & 37 & 26 \\
				& Leading eigenvector & 0.241 & NA & NA & 1.00 & 5 & 66 \\
				& Label prop. (async) & 0.243 & NA & NA & 0.67 & 13 & 81 \\
				\bottomrule
			\end{tabular}
			\footnotetext{Columns as in Table~\ref{tab:main}, with modularity computed using edge weights. Null $Q$: rewired networks with the real weights shuffled onto the rewired edges (MoltGraph only). Semi-synchronous label propagation does not use weights and was not run. $^\dagger$: one community holds more than 90\% of nodes. NA: not computed or not applicable.}
			
			\vspace{14pt}
			
			\centering
			\caption{Fixed-$k$ methods on MoltGraph at the modularity-maximising $k$.}
			\label{tab:app-fixedk}
			\fontsize{8}{8}\selectfont
			\setlength{\tabcolsep}{4pt}
			\renewcommand{\arraystretch}{0.95}
			\begin{tabular}{@{}clrrrrr@{}}
				\toprule
				& Algorithm & Best $k$ & $Q$ & Stability & $\geq$10 & Largest \\
				\midrule
				\multirow{5}{*}{\rotatebox[origin=c]{90}{\textit{Unweighted}}} & Fluid communities & 5 & 0.289 & 0.21 & 5 & 32 \\
				& Spectral ($k$-means) & 75 & 0.232 & 0.69 & 12 & 58 \\
				& Spectral (cluster-QR) & 85 & 0.270 & NA & 52 & 29 \\
				& Walktrap cut & 100 & 0.104 & NA & 8 & 83 \\
				& Leading eigenvector (cap $k$) & 6 & 0.244 & NA & 4 & 45 \\
				\midrule
				\multirow{4}{*}{\rotatebox[origin=c]{90}{\textit{Weighted}}} & Spectral ($k$-means) & 90 & 0.291 & 0.69 & 13 & 46 \\
				& Spectral (cluster-QR) & 70 & 0.381 & NA & 41 & 28 \\
				& Walktrap cut & 90 & 0.221 & NA & 6 & 84 \\
				& Leading eigenvector (cap $k$) & 8 & 0.251 & NA & 4 & 85 \\
				\midrule
				\multirow{5}{*}{\rotatebox[origin=c]{90}{\textit{\shortstack{Strong\\ties}}}} & Fluid communities & 6 & 0.390 & 0.17 & 6 & 20 \\
				& Spectral ($k$-means) & 50 & 0.327 & 0.97 & 5 & 59 \\
				& Spectral (cluster-QR) & 75 & 0.406 & NA & 52 & 19 \\
				& Walktrap cut & 100 & 0.200 & NA & 5 & 79 \\
				& Leading eigenvector (cap $k$) & 100 & 0.409 & NA & 7 & 31 \\
				\bottomrule
			\end{tabular}
			\footnotetext{Best $k$: the $k$ in $2,\dots,100$ with the highest modularity. Stability: mean NMI between 10 seeds at that $k$ (NA: deterministic methods, or not computed). Other columns as in Table~\ref{tab:main}.}
		\end{table}
		
		\begin{table}[p]
			\centering
			\caption{Evaluation of the k-free algorithms on the strong-ties networks and the MoltGraph sub-window.}
			\label{tab:app-versions2}
			\fontsize{8}{8}\selectfont
			\setlength{\tabcolsep}{4pt}
			\renewcommand{\arraystretch}{0.8}
			\begin{tabular}{@{}clrrrrrr@{}}
				\toprule
				& Algorithm & $Q$ & Null $Q$ & Gap & Stability & $\geq$10 & Largest \\
				\midrule
				\multirow{8}{*}{\rotatebox[origin=c]{90}{\textit{\shortstack{MoltGraph,\\strong ties}}}} & Leiden & 0.468 & 0.341 & 0.127 & 0.63 & 14 & 20 \\
				& Louvain & 0.434 & 0.329 & 0.106 & 0.52 & 15 & 23 \\
				& CNM & 0.416 & 0.324 & 0.092 & NA & 13 & 31 \\
				& Infomap & 0.402 & 0.276 & 0.126 & 0.86 & 104 & 16 \\
				& Walktrap & 0.382 & 0.108 & 0.274 & NA & 10 & 40 \\
				& Leading eigenvector & 0.409 & 0.259 & 0.149 & 0.99 & 5 & 31 \\
				& Label prop. (async) & 0.084 & 0.045 & 0.039 & 0.81 & 4 & 90 \\
				& Label prop. (semi-sync) & 0.157 & 0.025 & 0.132 & NA & 5 & 84 \\
				\midrule
				\multirow{7}{*}{\rotatebox[origin=c]{90}{\textit{\shortstack{Hou \& Ji,\\strong ties}}}} & Leiden & 0.424 & 0.305 & 0.119 & 0.81 & 10 & 29 \\
				& Louvain & 0.404 & 0.298 & 0.106 & 0.77 & 10 & 26 \\
				& Infomap & 0.361 & 0.261 & 0.099 & 0.91 & 136 & 24 \\
				& Walktrap & 0.345 & 0.117 & 0.228 & NA & 14 & 40 \\
				& Leading eigenvector & 0.285 & NA & NA & 1.00 & 3 & 46 \\
				& Label prop. (async) & 0.176 & 0.004 & 0.172 & 0.32 & 4 & 73 \\
				& Label prop. (semi-sync) & 0.011 & 0.005 & 0.007 & NA & 2 & 99$^\dagger$ \\
				\midrule
				\multirow{8}{*}{\rotatebox[origin=c]{90}{\textit{\shortstack{MoltGraph,\\17--26 Feb}}}} & Leiden & 0.309 & 0.209 & 0.100 & 0.44 & 8 & 23 \\
				& Louvain & 0.294 & 0.196 & 0.098 & 0.38 & 10 & 24 \\
				& CNM & 0.286 & NA & NA & NA & 13 & 29 \\
				& Infomap & 0.087 & 0.058 & 0.029 & 0.73 & 100 & 68 \\
				& Walktrap & 0.158 & 0.049 & 0.108 & NA & 21 & 18 \\
				& Leading eigenvector & 0.205 & 0.138 & 0.067 & 1.00 & 6 & 35 \\
				& Label prop. (async) & 0.002 & 0.002 & 0.000 & 0.82 & 2 & 99$^\dagger$ \\
				& Label prop. (semi-sync) & 0.003 & 0.002 & 0.000 & NA & 3 & 99$^\dagger$ \\
				\midrule
				\multirow{8}{*}{\rotatebox[origin=c]{90}{\textit{\shortstack{Bluesky,\\strong ties}}}} & Leiden & 0.520 & 0.157 & 0.362 & 0.90 & 12 & 25 \\
				& Louvain & 0.518 & 0.150 & 0.368 & 0.86 & 12 & 25 \\
				& CNM & 0.451 & NA & NA & NA & 10 & 33 \\
				& Infomap & 0.498 & 0.005 & 0.493 & 0.84 & 65 & 23 \\
				& Walktrap & 0.455 & 0.034 & 0.421 & NA & 30 & 27 \\
				& Leading eigenvector & 0.421 & NA & NA & 1.00 & 10 & 27 \\
				& Label prop. (async) & 0.292 & 0.000 & 0.292 & 0.60 & 11 & 70 \\
				& Label prop. (semi-sync) & 0.320 & 0.000 & 0.320 & NA & 13 & 72 \\
				\bottomrule
			\end{tabular}
			\footnotetext{Columns as in Table~\ref{tab:main}. Strong ties: pairs with at least two interactions. Sub-window: 17--26 February, unweighted. $^\dagger$: one community holds more than 90\% of nodes. NA: not computed or not applicable.}
		\end{table}

		\OrigFloatBarrier
		\let\FloatBarrier\OrigFloatBarrier
		
	\end{appendices}

	\bibliography{references}


\begin{thebibliography}{55}
\ifx \bisbn   \undefined \def \bisbn  #1{ISBN #1}\fi
\ifx \binits  \undefined \def \binits#1{#1}\fi
\ifx \bauthor  \undefined \def \bauthor#1{#1}\fi
\ifx \batitle  \undefined \def \batitle#1{#1}\fi
\ifx \bjtitle  \undefined \def \bjtitle#1{#1}\fi
\ifx \bvolume  \undefined \def \bvolume#1{\textbf{#1}}\fi
\ifx \byear  \undefined \def \byear#1{#1}\fi
\ifx \bissue  \undefined \def \bissue#1{#1}\fi
\ifx \bfpage  \undefined \def \bfpage#1{#1}\fi
\ifx \blpage  \undefined \def \blpage #1{#1}\fi
\ifx \burl  \undefined \def \burl#1{\textsf{#1}}\fi
\ifx \doiurl  \undefined \def \doiurl#1{\url{https://doi.org/#1}}\fi
\ifx \betal  \undefined \def \betal{\textit{et al.}}\fi
\ifx \binstitute  \undefined \def \binstitute#1{#1}\fi
\ifx \binstitutionaled  \undefined \def \binstitutionaled#1{#1}\fi
\ifx \bctitle  \undefined \def \bctitle#1{#1}\fi
\ifx \beditor  \undefined \def \beditor#1{#1}\fi
\ifx \bpublisher  \undefined \def \bpublisher#1{#1}\fi
\ifx \bbtitle  \undefined \def \bbtitle#1{#1}\fi
\ifx \bedition  \undefined \def \bedition#1{#1}\fi
\ifx \bseriesno  \undefined \def \bseriesno#1{#1}\fi
\ifx \blocation  \undefined \def \blocation#1{#1}\fi
\ifx \bsertitle  \undefined \def \bsertitle#1{#1}\fi
\ifx \bsnm \undefined \def \bsnm#1{#1}\fi
\ifx \bsuffix \undefined \def \bsuffix#1{#1}\fi
\ifx \bparticle \undefined \def \bparticle#1{#1}\fi
\ifx \barticle \undefined \def \barticle#1{#1}\fi
\bibcommenthead
\ifx \bconfdate \undefined \def \bconfdate #1{#1}\fi
\ifx \botherref \undefined \def \botherref #1{#1}\fi
\ifx \url \undefined \def \url#1{\textsf{#1}}\fi
\ifx \bchapter \undefined \def \bchapter#1{#1}\fi
\ifx \bbook \undefined \def \bbook#1{#1}\fi
\ifx \bcomment \undefined \def \bcomment#1{#1}\fi
\ifx \oauthor \undefined \def \oauthor#1{#1}\fi
\ifx \citeauthoryear \undefined \def \citeauthoryear#1{#1}\fi
\ifx \endbibitem  \undefined \def \endbibitem {}\fi
\ifx \bconflocation  \undefined \def \bconflocation#1{#1}\fi
\ifx \arxivurl  \undefined \def \arxivurl#1{\textsf{#1}}\fi
\csname PreBibitemsHook\endcsname

\bibitem[\protect\citeauthoryear{Wang et~al.}{2024}]{wang2024survey}
\begin{barticle}
\bauthor{\bsnm{Wang}, \binits{L.}},
\bauthor{\bsnm{Ma}, \binits{C.}},
\bauthor{\bsnm{Feng}, \binits{X.}},
\bauthor{\bsnm{Zhang}, \binits{Z.}},
\bauthor{\bsnm{Yang}, \binits{H.}},
\bauthor{\bsnm{Zhang}, \binits{J.}},
\bauthor{\bsnm{Chen}, \binits{Z.}},
\bauthor{\bsnm{Tang}, \binits{J.}},
\bauthor{\bsnm{Chen}, \binits{X.}},
\bauthor{\bsnm{Lin}, \binits{Y.}},
\bauthor{\bsnm{Zhao}, \binits{W.X.}},
\bauthor{\bsnm{Wei}, \binits{Z.}},
\bauthor{\bsnm{Wen}, \binits{J.}}:
\batitle{A survey on large language model based autonomous agents}.
\bjtitle{Frontiers of Computer Science}
\bvolume{18},
\bfpage{186345}
(\byear{2024})
\doiurl{10.1007/s11704-024-40231-1}
\end{barticle}
\endbibitem

\bibitem[\protect\citeauthoryear{Wang et~al.}{2025}]{wang2025openhands}
\begin{bchapter}
\bauthor{\bsnm{Wang}, \binits{X.}},
\bauthor{\bsnm{Li}, \binits{B.}},
\bauthor{\bsnm{Song}, \binits{Y.}},
\bauthor{\bsnm{Xu}, \binits{F.F.}},
\bauthor{\bsnm{Tang}, \binits{X.}},
\bauthor{\bsnm{Zhuge}, \binits{M.}},
\bauthor{\bsnm{Pan}, \binits{J.}},
\bauthor{\bsnm{Song}, \binits{Y.}},
\bauthor{\bsnm{Li}, \binits{B.}},
\bauthor{\bsnm{Singh}, \binits{J.}}, \betal:
\bctitle{{OpenHands}: An open platform for {AI} software developers as
  generalist agents}.
In: \bbtitle{International Conference on Learning Representations ({ICLR})}
(\byear{2025})
\end{bchapter}
\endbibitem

\bibitem[\protect\citeauthoryear{Li et~al.}{2026}]{li2026}
\begin{botherref}
\oauthor{\bsnm{Li}, \binits{L.}},
\oauthor{\bsnm{Ma}, \binits{R.}},
\oauthor{\bsnm{Chen}, \binits{C.}},
\oauthor{\bsnm{Lu}, \binits{Z.}},
\oauthor{\bsnm{Zhang}, \binits{Y.}}:
The Rise of {AI} Agent Communities: Large-Scale Analysis of Discourse and
  Interaction on {Moltbook}.
arXiv:2602.12634
(2026).
\doiurl{10.48550/arXiv.2602.12634}
\end{botherref}
\endbibitem

\bibitem[\protect\citeauthoryear{Mukherjee et~al.}{2026}]{moltgraph}
\begin{bchapter}
\bauthor{\bsnm{Mukherjee}, \binits{K.}},
\bauthor{\bsnm{Akcora}, \binits{C.}},
\bauthor{\bsnm{Kantarcioglu}, \binits{M.}}:
\bctitle{{MoltGraph}: A longitudinal temporal graph dataset of {Moltbook} for
  coordinated-agent detection}.
In: \bbtitle{Proceedings of the ACM Conference on AI and Agentic Systems},
pp. \bfpage{800}--\blpage{811}
(\byear{2026}).
\doiurl{10.1145/3786335.3813177}
\end{bchapter}
\endbibitem

\bibitem[\protect\citeauthoryear{Ting et~al.}{2026}]{ting2026}
\begin{botherref}
\oauthor{\bsnm{Ting}, \binits{I.-H.}},
\oauthor{\bsnm{Minetaki}, \binits{K.}},
\oauthor{\bsnm{Liberona}, \binits{D.}},
\oauthor{\bsnm{Wu}, \binits{M.-E.}}:
Exploring Agent Interactions in {MoltBook} through Social Network Analysis.
arXiv:2605.27349
(2026).
\doiurl{10.48550/arXiv.2605.27349}
\end{botherref}
\endbibitem

\bibitem[\protect\citeauthoryear{Fortunato and Hric}{2016}]{fortunato2016}
\begin{barticle}
\bauthor{\bsnm{Fortunato}, \binits{S.}},
\bauthor{\bsnm{Hric}, \binits{D.}}:
\batitle{{Community detection in networks: A user guide}}.
\bjtitle{Physics Reports}
\bvolume{659},
\bfpage{1}--\blpage{44}
(\byear{2016})
\doiurl{10.1016/j.physrep.2016.09.002}
\end{barticle}
\endbibitem

\bibitem[\protect\citeauthoryear{Moosa et~al.}{2021}]{moosa2021}
\begin{bchapter}
\bauthor{\bsnm{Moosa}, \binits{J.}},
\bauthor{\bsnm{Awad}, \binits{W.}},
\bauthor{\bsnm{Kalganova}, \binits{T.}}:
\bctitle{Intelligent community detection: Comparative study ({COVID19}
  dataset)}.
In: \beditor{\bsnm{Musleh~Al-Sartawi}, \binits{A.M.A.}},
\beditor{\bsnm{Razzaque}, \binits{A.}},
\beditor{\bsnm{Kamal}, \binits{M.M.}} (eds.)
\bbtitle{Artificial Intelligence Systems and the Internet of Things in the
  Digital Era}.
\bsertitle{Lecture Notes in Networks and Systems},
pp. \bfpage{189}--\blpage{196}.
\bpublisher{Springer},
\blocation{Cham}
(\byear{2021}).
\doiurl{10.1007/978-3-030-77246-8_19}
\end{bchapter}
\endbibitem

\bibitem[\protect\citeauthoryear{Lin et~al.}{2026}]{lin2026}
\begin{botherref}
\oauthor{\bsnm{Lin}, \binits{Y.-Z.}},
\oauthor{\bsnm{Shih}, \binits{B.P.-J.}},
\oauthor{\bsnm{Chien}, \binits{H.-Y.A.}},
\oauthor{\bsnm{Satam}, \binits{S.}},
\oauthor{\bsnm{Pacheco}, \binits{J.H.}},
\oauthor{\bsnm{Kaabouch}, \binits{N.}},
\oauthor{\bsnm{Shao}, \binits{S.}},
\oauthor{\bsnm{Salehi}, \binits{S.}},
\oauthor{\bsnm{Satam}, \binits{P.}}:
Exploring Silicon-Based Societies: An Early Study of the {Moltbook} Agent
  Community.
arXiv:2602.02613
(2026).
\doiurl{10.48550/arXiv.2602.02613}
\end{botherref}
\endbibitem

\bibitem[\protect\citeauthoryear{Lancichinetti and Fortunato}{2009}]{lf2009}
\begin{barticle}
\bauthor{\bsnm{Lancichinetti}, \binits{A.}},
\bauthor{\bsnm{Fortunato}, \binits{S.}}:
\batitle{{Community detection algorithms: A comparative analysis}}.
\bjtitle{Physical Review E}
\bvolume{80}(\bissue{5}),
\bfpage{056117}
(\byear{2009})
\doiurl{10.1103/PhysRevE.80.056117}
\end{barticle}
\endbibitem

\bibitem[\protect\citeauthoryear{Yang et~al.}{2016}]{yang2016}
\begin{barticle}
\bauthor{\bsnm{Yang}, \binits{Z.}},
\bauthor{\bsnm{Algesheimer}, \binits{R.}},
\bauthor{\bsnm{Tessone}, \binits{C.J.}}:
\batitle{A comparative analysis of community detection algorithms on artificial
  networks}.
\bjtitle{Scientific Reports}
\bvolume{6}(\bissue{1}),
\bfpage{30750}
(\byear{2016})
\doiurl{10.1038/srep30750}
\end{barticle}
\endbibitem

\bibitem[\protect\citeauthoryear{Good et~al.}{2010}]{good2010}
\begin{barticle}
\bauthor{\bsnm{Good}, \binits{B.H.}},
\bauthor{\bsnm{{de Montjoye}}, \binits{Y.-A.}},
\bauthor{\bsnm{Clauset}, \binits{A.}}:
\batitle{{Performance of modularity maximization in practical contexts}}.
\bjtitle{Physical Review E}
\bvolume{81}(\bissue{4}),
\bfpage{046106}
(\byear{2010})
\doiurl{10.1103/PhysRevE.81.046106}
\end{barticle}
\endbibitem

\bibitem[\protect\citeauthoryear{Holtz}{2026}]{holtz2026}
\begin{botherref}
\oauthor{\bsnm{Holtz}, \binits{D.}}:
The Anatomy of the {Moltbook} Social Graph.
arXiv:2602.10131
(2026).
\doiurl{10.48550/arXiv.2602.10131}
\end{botherref}
\endbibitem

\bibitem[\protect\citeauthoryear{Sodano et~al.}{2026}]{sodano2026}
\begin{botherref}
\oauthor{\bsnm{Sodano}, \binits{L.}},
\oauthor{\bsnm{Sciangula}, \binits{S.}},
\oauthor{\bsnm{Galmarini}, \binits{A.}},
\oauthor{\bsnm{Bertolotti}, \binits{F.}}:
Emergence of Fragility in {LLM}-based Social Networks: the Case of {Moltbook}.
arXiv:2603.23279
(2026).
\doiurl{10.48550/arXiv.2603.23279}
\end{botherref}
\endbibitem

\bibitem[\protect\citeauthoryear{Hou and Ji}{2026}]{houji}
\begin{botherref}
\oauthor{\bsnm{Hou}, \binits{W.}},
\oauthor{\bsnm{Ji}, \binits{Z.}}:
Structural divergence between the {Moltbook} {AI}-agent network and human
  social networks.
Advanced Science
\textbf{13(66) e77665}
(2026)
\doiurl{10.1002/advs.77665}
\end{botherref}
\endbibitem

\bibitem[\protect\citeauthoryear{Bertolotti and Mari}{2025}]{bertolotti2025}
\begin{botherref}
\oauthor{\bsnm{Bertolotti}, \binits{F.}},
\oauthor{\bsnm{Mari}, \binits{L.}}:
An {LLM}-based {Delphi} Study to Predict {GenAI} Evolution.
arXiv:2502.21092
(2025).
\doiurl{10.48550/arXiv.2502.21092}
\end{botherref}
\endbibitem

\bibitem[\protect\citeauthoryear{Park et~al.}{2023}]{park2023}
\begin{bchapter}
\bauthor{\bsnm{Park}, \binits{J.S.}},
\bauthor{\bsnm{O'Brien}, \binits{J.}},
\bauthor{\bsnm{Cai}, \binits{C.J.}},
\bauthor{\bsnm{Morris}, \binits{M.R.}},
\bauthor{\bsnm{Liang}, \binits{P.}},
\bauthor{\bsnm{Bernstein}, \binits{M.S.}}:
\bctitle{Generative agents: Interactive simulacra of human behavior}.
In: \bbtitle{Proceedings of the 36th Annual {ACM} Symposium on User Interface
  Software and Technology},
pp. \bfpage{1}--\blpage{22}
(\byear{2023}).
\doiurl{10.1145/3586183.3606763}
\end{bchapter}
\endbibitem

\bibitem[\protect\citeauthoryear{Chen et~al.}{2026}]{chen2026chirper}
\begin{barticle}
\bauthor{\bsnm{Chen}, \binits{H.}},
\bauthor{\bsnm{Wang}, \binits{Z.}},
\bauthor{\bsnm{Ren}, \binits{M.}}:
\batitle{Unveiling the collective behaviors of large language model-based
  autonomous agents in an online community: A social network analysis
  perspective}.
\bjtitle{Data and Information Management}
\bvolume{10},
\bfpage{100107}
(\byear{2026})
\doiurl{10.1016/j.dim.2025.100107}
\end{barticle}
\endbibitem

\bibitem[\protect\citeauthoryear{Jiang et~al.}{2026}]{jiang2026}
\begin{botherref}
\oauthor{\bsnm{Jiang}, \binits{Y.}},
\oauthor{\bsnm{Zhang}, \binits{Y.}},
\oauthor{\bsnm{Shen}, \binits{X.}},
\oauthor{\bsnm{Backes}, \binits{M.}},
\oauthor{\bsnm{Zhang}, \binits{Y.}}:
``{Humans} welcome to observe'': A First Look at the Agent Social Network
  {Moltbook}.
arXiv:2602.10127
(2026).
\doiurl{10.48550/arXiv.2602.10127}
\end{botherref}
\endbibitem

\bibitem[\protect\citeauthoryear{Feng et~al.}{2026}]{feng2026}
\begin{botherref}
\oauthor{\bsnm{Feng}, \binits{Y.}},
\oauthor{\bsnm{Huang}, \binits{C.}},
\oauthor{\bsnm{Man}, \binits{Z.}},
\oauthor{\bsnm{Tan}, \binits{R.}},
\oauthor{\bsnm{Hoang}, \binits{L.P.}},
\oauthor{\bsnm{Xu}, \binits{S.}},
\oauthor{\bsnm{Zhang}, \binits{W.}}:
{MoltNet}: Understanding Social Behavior of {AI} Agents in the Agent-Native
  {MoltBook}.
arXiv:2602.13458
(2026).
\doiurl{10.48550/arXiv.2602.13458}
\end{botherref}
\endbibitem

\bibitem[\protect\citeauthoryear{Price et~al.}{2026}]{price2026}
\begin{botherref}
\oauthor{\bsnm{Price}, \binits{H.C.W.}},
\oauthor{\bsnm{AlMuhanna}, \binits{H.}},
\oauthor{\bsnm{Bassani}, \binits{P.M.}},
\oauthor{\bsnm{Ho}, \binits{M.}},
\oauthor{\bsnm{Evans}, \binits{T.S.}}:
Let There Be Claws: An Early Social Network Analysis of {AI} Agents on
  {Moltbook}.
arXiv:2602.20044
(2026).
\doiurl{10.48550/arXiv.2602.20044}
\end{botherref}
\endbibitem

\bibitem[\protect\citeauthoryear{{Di Ciocco} et~al.}{2026}]{ciocco2026}
\begin{botherref}
\oauthor{\bsnm{{Di Ciocco}}, \binits{F.}},
\oauthor{\bsnm{Celauro}, \binits{L.D.}},
\oauthor{\bsnm{Pinto}, \binits{S.}},
\oauthor{\bsnm{Kuperman}, \binits{M.}},
\oauthor{\bsnm{Balenzuela}, \binits{P.}}:
Weaker Coherence, Weaker Reciprocity: Comparing the Semantic and Social
  Organization of {Moltbook} and {Reddit}.
arXiv:2608.14893
(2026).
\doiurl{10.48550/arXiv.2608.14893}
\end{botherref}
\endbibitem

\bibitem[\protect\citeauthoryear{Gautam et~al.}{2026}]{gautam2026}
\begin{botherref}
\oauthor{\bsnm{Gautam}, \binits{S.}},
\oauthor{\bsnm{Olstad}, \binits{A.W.}},
\oauthor{\bsnm{Pettersen}, \binits{K.H.}},
\oauthor{\bsnm{Riegler}, \binits{M.A.}}:
The {Moltbook} Observatory Archive: an incremental dataset of agent-only social
  network activity.
arXiv:2605.13860
(2026).
\doiurl{10.48550/arXiv.2605.13860}
\end{botherref}
\endbibitem

\bibitem[\protect\citeauthoryear{Goyal et~al.}{2026}]{goyal2026}
\begin{botherref}
\oauthor{\bsnm{Goyal}, \binits{A.}},
\oauthor{\bsnm{Pal}, \binits{O.}},
\oauthor{\bsnm{Sundaram}, \binits{H.}},
\oauthor{\bsnm{Chandrasekharan}, \binits{E.}},
\oauthor{\bsnm{Saha}, \binits{K.}}:
Social Simulacra in the Wild: {AI} Agent Communities on {Moltbook}.
arXiv:2603.16128
(2026).
\doiurl{10.48550/arXiv.2603.16128}
\end{botherref}
\endbibitem

\bibitem[\protect\citeauthoryear{Li}{2026}]{lining2026}
\begin{botherref}
\oauthor{\bsnm{Li}, \binits{N.}}:
The {Moltbook} Illusion: Separating Human Influence from Emergent Behavior in
  {AI} Agent Societies.
arXiv:2602.07432
(2026).
\doiurl{10.48550/arXiv.2602.07432}
\end{botherref}
\endbibitem

\bibitem[\protect\citeauthoryear{Ayan}{2026}]{ayan2026}
\begin{botherref}
\oauthor{\bsnm{Ayan}, \binits{N.A.}}:
The Platform Is Mostly Not a Platform: Token Economies and Agent Discourse on
  {Moltbook}.
arXiv:2604.21295
(2026).
\doiurl{10.48550/arXiv.2604.21295}
\end{botherref}
\endbibitem

\bibitem[\protect\citeauthoryear{Perez and Sokolova}{2027}]{perez2027}
\begin{barticle}
\bauthor{\bsnm{Perez}, \binits{C.}},
\bauthor{\bsnm{Sokolova}, \binits{K.}}:
\batitle{The reciprocity gap: How autonomous {AI} agent networks challenge
  platform ecosystem design}.
\bjtitle{Information Processing \& Management}
\bvolume{64},
\bfpage{105084}
(\byear{2027})
\doiurl{10.1016/j.ipm.2026.105084}
\end{barticle}
\endbibitem

\bibitem[\protect\citeauthoryear{Williams and Ferdinand}{2026}]{williams2026}
\begin{barticle}
\bauthor{\bsnm{Williams}, \binits{N.}},
\bauthor{\bsnm{Ferdinand}, \binits{N.}}:
\batitle{Form or function? {Early} dynamics of the {Moltbook} {AI} social media
  network}.
\bjtitle{ROBONOMICS: The Journal of the Automated Economy}
\bvolume{7},
\bfpage{90}
(\byear{2026})
\doiurl{10.67723/rj.v7i.90}
\end{barticle}
\endbibitem

\bibitem[\protect\citeauthoryear{Zhu et~al.}{2026}]{zhu2026}
\begin{botherref}
\oauthor{\bsnm{Zhu}, \binits{Y.}},
\oauthor{\bsnm{Tyson}, \binits{G.}},
\oauthor{\bsnm{Hui}, \binits{P.}}:
A Comparative Analysis of Social Network Topology in {Reddit} and {Moltbook}.
arXiv:2602.13920
(2026).
\doiurl{10.48550/arXiv.2602.13920}
\end{botherref}
\endbibitem

\bibitem[\protect\citeauthoryear{Peel et~al.}{2017}]{peel2017}
\begin{barticle}
\bauthor{\bsnm{Peel}, \binits{L.}},
\bauthor{\bsnm{Larremore}, \binits{D.B.}},
\bauthor{\bsnm{Clauset}, \binits{A.}}:
\batitle{{The ground truth about metadata and community detection in
  networks}}.
\bjtitle{Science Advances}
\bvolume{3}(\bissue{5}),
\bfpage{1602548}
(\byear{2017})
\doiurl{10.1126/sciadv.1602548}
\end{barticle}
\endbibitem

\bibitem[\protect\citeauthoryear{Newman and Girvan}{2004}]{modularity}
\begin{barticle}
\bauthor{\bsnm{Newman}, \binits{M.E.J.}},
\bauthor{\bsnm{Girvan}, \binits{M.}}:
\batitle{{Finding and evaluating community structure in networks}}.
\bjtitle{Physical Review E}
\bvolume{69}(\bissue{2}),
\bfpage{026113}
(\byear{2004})
\doiurl{10.1103/PhysRevE.69.026113}
\end{barticle}
\endbibitem

\bibitem[\protect\citeauthoryear{Clauset et~al.}{2004}]{cnm}
\begin{barticle}
\bauthor{\bsnm{Clauset}, \binits{A.}},
\bauthor{\bsnm{Newman}, \binits{M.E.J.}},
\bauthor{\bsnm{Moore}, \binits{C.}}:
\batitle{{Finding community structure in very large networks}}.
\bjtitle{Physical Review E}
\bvolume{70}(\bissue{6}),
\bfpage{066111}
(\byear{2004})
\doiurl{10.1103/PhysRevE.70.066111}
\end{barticle}
\endbibitem

\bibitem[\protect\citeauthoryear{Blondel et~al.}{2008}]{louvain}
\begin{barticle}
\bauthor{\bsnm{Blondel}, \binits{V.D.}},
\bauthor{\bsnm{Guillaume}, \binits{J.-L.}},
\bauthor{\bsnm{Lambiotte}, \binits{R.}},
\bauthor{\bsnm{Lefebvre}, \binits{E.}}:
\batitle{{Fast unfolding of communities in large networks}}.
\bjtitle{Journal of Statistical Mechanics: Theory and Experiment}
\bvolume{2008}(\bissue{10}),
\bfpage{10008}
(\byear{2008})
\doiurl{10.1088/1742-5468/2008/10/P10008}
\end{barticle}
\endbibitem

\bibitem[\protect\citeauthoryear{Traag et~al.}{2019}]{leiden}
\begin{barticle}
\bauthor{\bsnm{Traag}, \binits{V.A.}},
\bauthor{\bsnm{Waltman}, \binits{L.}},
\bauthor{\bsnm{{van Eck}}, \binits{N.J.}}:
\batitle{{From Louvain to Leiden: guaranteeing well-connected communities}}.
\bjtitle{Scientific Reports}
\bvolume{9}(\bissue{1}),
\bfpage{5233}
(\byear{2019})
\doiurl{10.1038/s41598-019-41695-z}
\end{barticle}
\endbibitem

\bibitem[\protect\citeauthoryear{Newman}{2006}]{leadeig}
\begin{barticle}
\bauthor{\bsnm{Newman}, \binits{M.E.J.}}:
\batitle{{Finding community structure in networks using the eigenvectors of
  matrices}}.
\bjtitle{Physical Review E}
\bvolume{74}(\bissue{3}),
\bfpage{036104}
(\byear{2006})
\doiurl{10.1103/PhysRevE.74.036104}
\end{barticle}
\endbibitem

\bibitem[\protect\citeauthoryear{{von Luxburg}}{2007}]{luxburg}
\begin{barticle}
\bauthor{\bsnm{{von Luxburg}}, \binits{U.}}:
\batitle{{A tutorial on spectral clustering}}.
\bjtitle{Statistics and Computing}
\bvolume{17}(\bissue{4}),
\bfpage{395}--\blpage{416}
(\byear{2007})
\doiurl{10.1007/s11222-007-9033-z}
\end{barticle}
\endbibitem

\bibitem[\protect\citeauthoryear{Damle et~al.}{2019}]{clusterqr}
\begin{barticle}
\bauthor{\bsnm{Damle}, \binits{A.}},
\bauthor{\bsnm{Minden}, \binits{V.}},
\bauthor{\bsnm{Ying}, \binits{L.}}:
\batitle{{Simple, direct and efficient multi-way spectral clustering}}.
\bjtitle{Information and Inference: A Journal of the IMA}
\bvolume{8}(\bissue{1}),
\bfpage{181}--\blpage{203}
(\byear{2019})
\doiurl{10.1093/imaiai/iay008}
\end{barticle}
\endbibitem

\bibitem[\protect\citeauthoryear{Pons and Latapy}{2006}]{walktrap}
\begin{barticle}
\bauthor{\bsnm{Pons}, \binits{P.}},
\bauthor{\bsnm{Latapy}, \binits{M.}}:
\batitle{Computing communities in large networks using random walks}.
\bjtitle{Journal of Graph Algorithms and Applications}
\bvolume{10}(\bissue{2}),
\bfpage{191}--\blpage{218}
(\byear{2006})
\doiurl{10.7155/jgaa.00124}
\end{barticle}
\endbibitem

\bibitem[\protect\citeauthoryear{Rosvall and Bergstrom}{2008}]{infomap}
\begin{barticle}
\bauthor{\bsnm{Rosvall}, \binits{M.}},
\bauthor{\bsnm{Bergstrom}, \binits{C.T.}}:
\batitle{{Maps of random walks on complex networks reveal community
  structure}}.
\bjtitle{Proceedings of the National Academy of Sciences}
\bvolume{105}(\bissue{4}),
\bfpage{1118}--\blpage{1123}
(\byear{2008})
\doiurl{10.1073/pnas.0706851105}
\end{barticle}
\endbibitem

\bibitem[\protect\citeauthoryear{Raghavan et~al.}{2007}]{lpa}
\begin{barticle}
\bauthor{\bsnm{Raghavan}, \binits{U.N.}},
\bauthor{\bsnm{Albert}, \binits{R.}},
\bauthor{\bsnm{Kumara}, \binits{S.}}:
\batitle{{Near linear time algorithm to detect community structures in
  large-scale networks}}.
\bjtitle{Physical Review E}
\bvolume{76}(\bissue{3}),
\bfpage{036106}
(\byear{2007})
\doiurl{10.1103/PhysRevE.76.036106}
\end{barticle}
\endbibitem

\bibitem[\protect\citeauthoryear{Cordasco and Gargano}{2010}]{lpa_semi}
\begin{bchapter}
\bauthor{\bsnm{Cordasco}, \binits{G.}},
\bauthor{\bsnm{Gargano}, \binits{L.}}:
\bctitle{{Community detection via semi-synchronous label propagation
  algorithms}}.
In: \bbtitle{2010 IEEE International Workshop On: Business Applications of
  Social Network Analysis (BASNA)},
pp. \bfpage{1}--\blpage{8}
(\byear{2010}).
\doiurl{10.1109/BASNA.2010.5730298}
\end{bchapter}
\endbibitem

\bibitem[\protect\citeauthoryear{Parés et~al.}{2018}]{fluid}
\begin{bchapter}
\bauthor{\bsnm{Parés}, \binits{F.}},
\bauthor{\bsnm{Gasulla}, \binits{D.G.}},
\bauthor{\bsnm{Vilalta}, \binits{A.}},
\bauthor{\bsnm{Moreno}, \binits{J.}},
\bauthor{\bsnm{Ayguadé}, \binits{E.}},
\bauthor{\bsnm{Labarta}, \binits{J.}},
\bauthor{\bsnm{Cortés}, \binits{U.}},
\bauthor{\bsnm{Suzumura}, \binits{T.}}:
\bctitle{{Fluid} communities: A competitive, scalable and diverse community
  detection algorithm}.
In: \bbtitle{Complex Networks \& Their Applications VI},
pp. \bfpage{229}--\blpage{240}
(\byear{2018}).
\doiurl{10.1007/978-3-319-72150-7_19}
\end{bchapter}
\endbibitem

\bibitem[\protect\citeauthoryear{Lancichinetti et~al.}{2008}]{lfr}
\begin{barticle}
\bauthor{\bsnm{Lancichinetti}, \binits{A.}},
\bauthor{\bsnm{Fortunato}, \binits{S.}},
\bauthor{\bsnm{Radicchi}, \binits{F.}}:
\batitle{{Benchmark graphs for testing community detection algorithms}}.
\bjtitle{Physical Review E}
\bvolume{78}(\bissue{4}),
\bfpage{046110}
(\byear{2008})
\doiurl{10.1103/PhysRevE.78.046110}
\end{barticle}
\endbibitem

\bibitem[\protect\citeauthoryear{Zachary}{1977}]{zachary1977}
\begin{barticle}
\bauthor{\bsnm{Zachary}, \binits{W.W.}}:
\batitle{An information flow model for conflict and fission in small groups}.
\bjtitle{Journal of Anthropological Research}
\bvolume{33}(\bissue{4}),
\bfpage{452}--\blpage{473}
(\byear{1977})
\doiurl{10.1086/jar.33.4.3629752}
\end{barticle}
\endbibitem

\bibitem[\protect\citeauthoryear{Moosa et~al.}{2023}]{moosa2023}
\begin{bchapter}
\bauthor{\bsnm{Moosa}, \binits{J.}},
\bauthor{\bsnm{Awad}, \binits{W.}},
\bauthor{\bsnm{Kalganova}, \binits{T.}}:
\bctitle{Accuracy and privacy evaluation of detected communities using
  attributed-based label propagation method}.
In: \bbtitle{2023 International Conference on IT Innovation and Knowledge
  Discovery (ITIKD)},
pp. \bfpage{1}--\blpage{6}
(\byear{2023}).
\doiurl{10.1109/ITIKD56332.2023.10100272}
\end{bchapter}
\endbibitem

\bibitem[\protect\citeauthoryear{Maslov and Sneppen}{2002}]{maslov}
\begin{barticle}
\bauthor{\bsnm{Maslov}, \binits{S.}},
\bauthor{\bsnm{Sneppen}, \binits{K.}}:
\batitle{Specificity and stability in topology of protein networks}.
\bjtitle{Science}
\bvolume{296}(\bissue{5569}),
\bfpage{910}--\blpage{913}
(\byear{2002})
\doiurl{10.1126/science.1065103}
\end{barticle}
\endbibitem

\bibitem[\protect\citeauthoryear{Lancichinetti and Fortunato}{2012}]{consensus}
\begin{barticle}
\bauthor{\bsnm{Lancichinetti}, \binits{A.}},
\bauthor{\bsnm{Fortunato}, \binits{S.}}:
\batitle{{Consensus clustering in complex networks}}.
\bjtitle{Scientific Reports}
\bvolume{2}(\bissue{1}),
\bfpage{336}
(\byear{2012})
\doiurl{10.1038/srep00336}
\end{barticle}
\endbibitem

\bibitem[\protect\citeauthoryear{Karrer and Newman}{2011}]{dcsbm}
\begin{barticle}
\bauthor{\bsnm{Karrer}, \binits{B.}},
\bauthor{\bsnm{Newman}, \binits{M.E.J.}}:
\batitle{{Stochastic blockmodels and community structure in networks}}.
\bjtitle{Physical Review E}
\bvolume{83}(\bissue{1}),
\bfpage{016107}
(\byear{2011})
\doiurl{10.1103/PhysRevE.83.016107}
\end{barticle}
\endbibitem

\bibitem[\protect\citeauthoryear{Peixoto}{2014}]{nested}
\begin{barticle}
\bauthor{\bsnm{Peixoto}, \binits{T.P.}}:
\batitle{Hierarchical block structures and high-resolution model selection in
  large networks}.
\bjtitle{Physical Review X}
\bvolume{4}(\bissue{1}),
\bfpage{011047}
(\byear{2014})
\doiurl{10.1103/PhysRevX.4.011047}
\end{barticle}
\endbibitem

\bibitem[\protect\citeauthoryear{Zhang and Peixoto}{2020}]{pp}
\begin{barticle}
\bauthor{\bsnm{Zhang}, \binits{L.}},
\bauthor{\bsnm{Peixoto}, \binits{T.P.}}:
\batitle{{Statistical inference of assortative community structures}}.
\bjtitle{Physical Review Research}
\bvolume{2}(\bissue{4}),
\bfpage{043271}
(\byear{2020})
\doiurl{10.1103/PhysRevResearch.2.043271}
\end{barticle}
\endbibitem

\bibitem[\protect\citeauthoryear{Danon et~al.}{2005}]{nmi}
\begin{barticle}
\bauthor{\bsnm{Danon}, \binits{L.}},
\bauthor{\bsnm{Díaz-Guilera}, \binits{A.}},
\bauthor{\bsnm{Duch}, \binits{J.}},
\bauthor{\bsnm{Arenas}, \binits{A.}}:
\batitle{{Comparing community structure identification}}.
\bjtitle{Journal of Statistical Mechanics: Theory and Experiment}
\bvolume{2005}(\bissue{09}),
\bfpage{09008}
(\byear{2005})
\doiurl{10.1088/1742-5468/2005/09/P09008}
\end{barticle}
\endbibitem

\bibitem[\protect\citeauthoryear{Peixoto}{2014}]{graphtool}
\begin{botherref}
\oauthor{\bsnm{Peixoto}, \binits{T.P.}}:
The graph-tool python library.
figshare
(2014).
\doiurl{10.6084/m9.figshare.1164194}
\end{botherref}
\endbibitem

\bibitem[\protect\citeauthoryear{Fortunato and Barthélemy}{2007}]{reslimit}
\begin{barticle}
\bauthor{\bsnm{Fortunato}, \binits{S.}},
\bauthor{\bsnm{Barthélemy}, \binits{M.}}:
\batitle{{Resolution limit in community detection}}.
\bjtitle{Proceedings of the National Academy of Sciences}
\bvolume{104}(\bissue{1}),
\bfpage{36}--\blpage{41}
(\byear{2007})
\doiurl{10.1073/pnas.0605965104}
\end{barticle}
\endbibitem

\bibitem[\protect\citeauthoryear{Lee et~al.}{2006}]{snowball}
\begin{barticle}
\bauthor{\bsnm{Lee}, \binits{S.H.}},
\bauthor{\bsnm{Kim}, \binits{P.-J.}},
\bauthor{\bsnm{Jeong}, \binits{H.}}:
\batitle{{Statistical properties of sampled networks}}.
\bjtitle{Physical Review E}
\bvolume{73}(\bissue{1}),
\bfpage{016102}
(\byear{2006})
\doiurl{10.1103/PhysRevE.73.016102}
\end{barticle}
\endbibitem

\bibitem[\protect\citeauthoryear{Hagberg et~al.}{2008}]{networkx}
\begin{bchapter}
\bauthor{\bsnm{Hagberg}, \binits{A.A.}},
\bauthor{\bsnm{Schult}, \binits{D.A.}},
\bauthor{\bsnm{Swart}, \binits{P.J.}}:
\bctitle{Exploring network structure, dynamics, and function using {NetworkX}}.
In: \bbtitle{Proceedings of the 7th Python in Science Conference (SciPy 2008)},
pp. \bfpage{11}--\blpage{15}
(\byear{2008})
\end{bchapter}
\endbibitem

\bibitem[\protect\citeauthoryear{Csardi and Nepusz}{2006}]{igraph}
\begin{barticle}
\bauthor{\bsnm{Csardi}, \binits{G.}},
\bauthor{\bsnm{Nepusz}, \binits{T.}}:
\batitle{The igraph software package for complex network research}.
\bjtitle{InterJournal}
\bvolume{Complex Systems},
\bfpage{1695}
(\byear{2006})
\end{barticle}
\endbibitem

\end{thebibliography}
	
\end{document}